\documentclass[twocolumn,trackchanges]{aastex701}

\usepackage{amsmath, mathtools, physics, color}
\graphicspath{{./}{figures/}}

\begin{document}

\title{Millimeter Synchrotron Emission from Radially Structured AGN Coronae: a Magnetic-Field Profile for IC~4329A}

\correspondingauthor{Momoka Hamamoto}
\author[orcid=0009-0005-4575-7087]{Momoka Hamamoto}
\affiliation{Department of Earth and Space Science, Graduate School of Science, The University of Osaka, 1-1 Machikaneyama, Toyonaka, Osaka 560-0043, Japan}
\email[show]{hamamoto@astro-osaka.jp}

\author[0000-0002-7272-1136]{Yoshiyuki Inoue}
\affiliation{College of Systems Engineering and Science, Shibaura Institute of Technology, 307 Fukasaku, Minuma, Saitama 337-8570, Japan}
\email{yinoue@shibaura-it.ac.jp}

\author[0000-0003-4384-9568]{Akihiro Doi}
\affiliation{Institute of Space and Astronautical Science (ISAS), Japan Aerospace Exploration Agency (JAXA), 3-1-1 Yoshinodai, Chuo-ku, Sagamihara, Kanagawa 252-5210, Japan}
\affiliation{Department of Space and Astronautical Science, SOKENDAI, 3-1-1 Yoshinodai, Chuo-ku, Sagamihara, Kanagawa 252-5210, Japan}
\email{doi.akihiro@jaxa.jp}

\begin{abstract}
We present a synchrotron emission model for radio-quiet active galactic nucleus (AGN) coronae in which the magnetic field strength, electron temperature, and electron density vary with radius as power laws and the corona extends along the accretion disk. Because each radius radiates a synchrotron self-absorbed (SSA) spectrum peaking at its own local SSA frequency, the observed millimeter (mm) spectral slope can be set by the radial profiles rather than by the non-thermal electron index alone, which offers a natural mechanism for the diversity of mm slopes among radio-quiet AGNs. Applied to the radio-to-mm data of the Seyfert galaxy IC~4329A, our model shows that the mm-emitting region extends to $\sim260\,R_g$, an order of magnitude larger than the X-ray-emitting region, in which the magnetic field decreases from $\sim70$~G at the inner radius of $6\,R_g$ to $\sim5$~G at the outer edge. Even the inner field is far below equipartition with the ions of the two-temperature corona, implying a plasma beta of $\sim 500$ and a magnetic field that is not the energy reservoir heating the corona. We also construct an SSA-superposition model that sums one-zone SSA spectra over the distribution of SSA frequencies and maps its parameters onto the physical coronal parameters in closed form.
\end{abstract}


\section{Introduction}
\label{sec:introduction}
Active galactic nuclei (AGNs) are classified as radio-loud or radio-quiet according to the strength of their radio emission relative to the optical output \citep{Kellermann1989}; radio-loud AGNs host powerful relativistic jets. About 90\% of AGNs are radio-quiet (RQAGNs), but they are not radio-silent. Their radio emission is faint but ubiquitous, and its origin remains debated, with weak jets, coronae, disk winds, and star formation in the host galaxy all potentially contributing \citep[e.g.,][]{Panessa2019}.

Nearly all AGNs host a compact, X-ray-emitting corona close to the central black hole \citep[e.g.,][]{DeMarco2013, Uttley2014}, with an electron temperature of $\sim50$ to 100~keV, a Thomson optical depth of order unity \citep[e.g.,][]{Brenneman2014,Fabian2015,Ricci2018MNRAS.480.1819R,Kamraj2022}, and a size of roughly ten gravitational radii \citep[e.g.,][]{Dai2010,Chartas2016}. What maintains such a hot plasma remains unresolved, and magnetic dissipation has long been the leading candidate. In the solar-corona analogy originally proposed for accreting black holes, magnetic flux generated in the disk rises buoyantly and releases its energy above the disk \citep{Galeev1979,Haardt1991ApJ...380L..51H,DiMatteo1998,MerloniFabian2001,Liu2002ApJ...572L.173L}. Local simulations starting from a weak field \citep{Jiang2014} and global simulations threaded by a strong large-scale poloidal flux \citep{Liska2022ApJ...935L...1L} both form a magnetically supported corona, but its degree of magnetization depends on the assumed field configuration and has yet to converge. The weakness of jets in RQAGNs constrains the coherent large-scale poloidal flux rather than the total magnetic energy, and a corona that is gas-pressure dominated on average can still host locally amplified reconnection sites \citep{Inoue2024PASJ...76..996I}. The question is therefore not whether the corona is magnetized, but how strong the field is, how it is distributed, and where it is dissipated.

Radio and, in particular, millimeter (mm) observations offer one of the few direct probes of this field. RQAGNs with strong X-ray emission show a nearly universal spectral peak in the mm band \citep{Behar2015,Doi2016PASJ...68...56D,Inoue2018,Kawamuro2022}, the mm emission correlates with the X-ray luminosity \citep{Behar2018,Kawamuro2022,Ricci2023,Venselaar2026}, mm variability on timescales of days to weeks indicates a compact emitting region \citep{Shablovinskaya2024, Michiyama2024, Jana2025, Doi2026}, and a compact mm component is identified in the neutrino-emitting Seyfert galaxy NGC~1068 \citep{Inoue2020ApJ...891L..33I,Michiyama2023PASJ...75..874M}. Interpreted as synchrotron self-absorbed emission from a uniform corona, the mm peak yields fields of only $\sim10$ to $30$~G on scales of $\sim10^{2}$ gravitational radii \citep{Inoue2018,Michiyama2023PASJ...75..874M,delPalacio2025A&A...701A..41D}, corresponding to a corona with a plasma beta, the ratio of the gas to the magnetic pressure, well above unity \citep{Inoue2024PASJ...76..996I}. These values fall well below the field required to power the X-ray emission magnetically in a compact corona \citep[see e.g.,][]{Liu2002ApJ...572L.173L}, and they are measured on a scale ten times larger than the X-ray-emitting region. Whether the mm emission probes the compact X-ray corona itself, a physically distinct region surrounding it, or a single structure with a strong radial gradient is the question that motivates this work.

The non-thermal activity of AGN coronae has also drawn attention from a multi-messenger perspective. IceCube has reported evidence for TeV neutrinos from Seyfert galaxies \citep{IceCube2020PhRvL.124e1103A,IceCube2022Sci...378..538I,IceCube2026ApJ..1000L..26A}. Because these neutrinos are not accompanied by comparable GeV gamma rays, the production site must be compact and opaque to gamma rays, for which the X-ray corona is a natural candidate. The coronal parameters inferred from mm spectra have been used to evaluate the neutrino output of Seyfert coronae \citep[e.g.,][]{Inoue2020ApJ...891L..33I}. The coronal magnetic field and its radial structure are therefore relevant to the origin of the neutrinos as well. Non-thermal electrons in the corona are likewise expected to produce an MeV tail through Comptonization \citep{Inoue2008,Inoue2019,Groselj2026}. Given such a population, the characteristic rise of the mm spectrum through $\sim10$ to $100$~GHz, with spectral indices from $-0.05$ to $0.88$ \citep{Jana2025,VenselaarPrep}, is naturally interpreted as synchrotron self-absorption (SSA), and one-zone SSA models of a uniform, spherical corona reproduce the observed mm peak \citep{Inoue2014,Inoue2018,Mutie2025MNRAS.539..808M, delPalacio2025A&A...701A..41D}.

Two features of these one-zone models are now difficult to sustain. The first is the geometry. Spectro-polarimetric observations with the Imaging X-ray Polarimetry Explorer (IXPE) disfavor a spherical corona and favor a geometry extended along the accretion disk \citep{Saade2024,Tagliacozzo2025}. A lamppost geometry can reproduce some of the IXPE results \citep{Kammoun2026} and has traditionally been favored because it accounts for the strength of the reprocessed iron line \citep{MiniuttiFabian2004}, but it struggles to reproduce the Fe-K line variability \citep{Mizumoto2018}, and reverberation mapping points toward a spatially extended corona \citep{Buffoli2026}. The second is the uniformity and size. The sizes inferred from the mm band, of order $10^{2}$ gravitational radii, exceed the X-ray-emitting region by an order of magnitude. Alternative pictures therefore place the mm emission outside the compact corona, in an extended outflow magnetically connected to it \citep{Hankla2026ApJ...997..224H} or in shocks driven by disk winds, although the latter produce steep spectra that peak at centimeter wavelengths \citep{Yamada2024ApJ...968..116Y}. In this paper we instead treat the corona as a radially extended, magnetized region along the accretion disk, whose properties vary with radius and whose innermost part emits the X-rays; the mm and X-ray emission then need not arise from the same radii. Unresolved radio-to-mm spectra alone cannot distinguish this picture from an outflow, and we return to this point in Section~\ref{sec:discussion}.

A radially structured corona also addresses a separate puzzle, the diversity of mm spectral slopes among RQAGNs \citep{Kawamuro2022,VenselaarPrep}. In a uniform one-zone model, the optically thin slope is set by the non-thermal electron index $p$, which is related to the spectral index $\alpha$ by $p=2\alpha+1$ for $F_\nu\propto\nu^{-\alpha}$, where $F_\nu$ is the flux density. Reproducing the observed indices of $-0.05$ to 0.88 with optically thin emission then requires $p$ to range from $\sim1$ to 3 across the population, which is difficult to reconcile with a single acceleration mechanism \citep{Ly2026ApJ..1004...27L}. The analogous problem for relativistic jets was resolved by \citet{BlandfordKonigl1979}, who showed that a flat radio spectrum arises naturally from the superposition of self-absorbed synchrotron emission from radially varying regions of the jet, without an unusually flat electron distribution. If the corona likewise becomes thinner and more weakly magnetized away from the black hole, a broad range of apparent mm slopes can emerge from a modest range of $p$. \citet{RaginskiLaor2016} explored this idea with a synchrotron corona model with radially dependent parameters and showed that it produces a flat radio slope. Their corona, however, extended to $\sim6\times10^{5}$ gravitational radii for a black hole mass of $10^{8}\,M_\odot$ ($\sim3$~pc), far larger than the X-ray-emitting region, and the model addressed the radio slope rather than the mm peak and was not fitted to observed spectra.

In this work we construct a synchrotron emission model for a corona extended along the accretion disk, considering cylindrical and sandwich geometries, with a spherical geometry retained for comparison with previous studies (Section~\ref{sec:numerical_model}). We show how the radial structure and the geometry shape the mm spectrum (Section~\ref{sec:spectral_properties}) and develop a computationally efficient analytical approximation, together with closed-form relations that convert its fitted parameters into the physical coronal parameters (Section~\ref{sec:analytic_model}). Because the local SSA frequency encodes the local magnetic field strength, the model constrains a radial field profile rather than a single field value, which is the quantity relevant to the magnetization and heating of the corona discussed above. We apply the model to the radio-to-mm observations of the Seyfert galaxy IC~4329A (Section~\ref{sec:ic4329a}), discuss the implications and limitations (Section~\ref{sec:discussion}), and summarize our conclusions (Section~\ref{sec:conclusion}). Throughout this paper, we adopt the standard cosmological parameters of $(h, \Omega_{\rm M}, \Omega_\Lambda) = (0.7, 0.3, 0.7)$.

\section{Synchrotron Emission from a Radially Structured Corona}\label{sec:numerical_model}

\subsection{Coronal Geometry and Radial Profiles}
\label{sec:geometry}

\begin{figure*}
  \centering
  \includegraphics[width=1.0\textwidth]{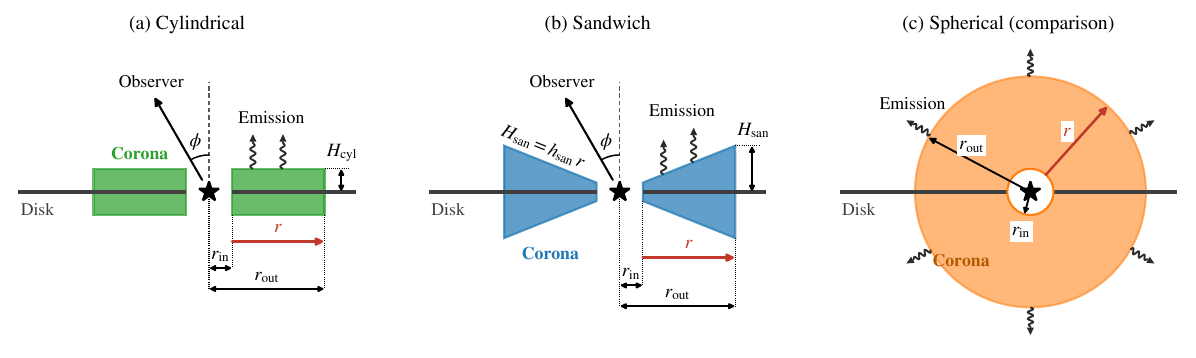}  
  \caption{Schematic edge-on cross sections of the three coronal geometries: (a) cylindrical, (b) sandwich, and (c) spherical. The star marks the black hole and the dark bar the accretion disk. The corona extends from $r_{\rm in}$ to $r_{\rm out}$. Red arrows show the coordinate $r$ along which the coronal properties vary, which is the cylindrical radius for (a) and (b) and the spherical radius for (c). Wavy arrows show escaping photons: along the jet axis for (a) and (b), viewed by the observer at an inclination $\phi$, and isotropically for (c). The scale height is measured from the midplane and is constant for the cylindrical corona ($H_{\rm cyl}=0.1\,r_{\rm out}$) and proportional to radius for the sandwich corona ($H_{\rm san}=h_\mathrm{san}r$). All three panels share the same scale and the same midplane.}
  \label{fig:geometry_sketch}
\end{figure*} 

We consider three coronal geometries (Figure~\ref{fig:geometry_sketch}). As a first step toward modeling a corona extended along the accretion disk, we adopt a cylindrical geometry (Figure~\ref{fig:geometry_sketch}(a)). To examine how the geometry affects the emitted spectrum, we also consider a sandwich geometry (Figure~\ref{fig:geometry_sketch}(b)) and, for comparison with previous one-zone models, a spherical geometry (Figure~\ref{fig:geometry_sketch}(c)). The spherical model differs from previous studies in that the physical parameters vary with radius, which allows the effect of the radial structure to be separated from that of the geometry.

In all geometries, the corona extends from an inner radius $r_{\rm in}=6R_g$, the innermost stable circular orbit of a Schwarzschild black hole \citep{Bardeen1972}, to an outer radius $r_{\rm out}$, where $R_g\equiv GM_{\rm BH}/c^2$ is the gravitational radius. For the cylindrical corona, the half-thickness $H_{\rm cyl}$, measured from the midplane, is constant. For the sandwich corona, the half-thickness grows linearly with radius, $H_{\rm san}(r)=h_{\rm san}\,r$, where $h_{\rm san}$ is a dimensionless aspect ratio. The coordinate $r$ denotes the cylindrical radius, that is, the distance from the symmetry axis, for the cylindrical and sandwich geometries, and the distance from the black hole for the spherical geometry.

For the cylindrical and sandwich geometries, the observer views the corona at an inclination angle $\phi$ from the symmetry axis. The accretion disk is assumed to be opaque, so that only the half of the corona on the near side of the disk contributes to the observed flux. The inclination enters in two ways: through the projected area of the corona, which scales as $\cos\phi$, and through the path length along the line of sight, which scales as $1/\cos\phi$ (Section~\ref{sec:synchrotron_emission}). For the spherical geometry, the emission is isotropic and $\phi$ does not enter. As in previous one-zone models, the disk is neglected for the spherical geometry, so that the whole corona contributes to the observed flux.

To describe a spatially inhomogeneous corona, we assume power-law radial profiles for the magnetic field strength, the electron temperature, and the thermal electron density,
\begin{align}
    B(r)&=B_0\left(\frac{r}{r_{\rm in}}\right)^{-w_B},\label{eq:B_profile}\\
    \theta_e(r)&=\theta_{e,0}\left(\frac{r}{r_{\rm in}}\right)^{-w_T},\label{eq:T_profile}\\
    n_{\rm th}(r)&=n_{\rm th,0}\left(\frac{r}{r_{\rm in}}\right)^{-w_n},\label{eq:n_profile}
\end{align}
where $\theta_e(r)\equiv k_BT_e(r)/(m_ec^2)$ is the dimensionless electron temperature and $B_0$, $\theta_{e,0}$, and $n_{\rm th,0}$ are the values at the inner radius. The radial indices $w_B$, $w_T$, and $w_n$ are taken to be non-negative, so that the field, temperature, and density decrease outward or remain constant. A larger index corresponds to a steeper outward decline, and an index of zero to a uniform profile.

The density normalization $n_{\rm th,0}$ is set by the Thomson optical depth $\tau_{\rm T}$ from X-ray spectral fits (Section~\ref{sec:ic4329a_setup}). For the cylindrical and sandwich geometries, $\tau_{\rm T}$ is defined as the vertical optical depth at the inner radius,
\begin{equation}
    n_{\rm th,0}=\frac{\tau_{\rm T}}{\sigma_{\rm T}\,l},\label{eq:n0_slab}
\end{equation}
where $\sigma_{\rm T}$ is the Thomson cross section and $l=H_{\rm cyl}$ (cylindrical) or $H_{\rm san}(r_{\rm in})$ (sandwich). The local vertical optical depth varies with radius as $\tau_{\rm T}(r/r_{\rm in})^{-w_n}$ for the cylindrical geometry and $\tau_{\rm T}(r/r_{\rm in})^{1-w_n}$ for the sandwich geometry. We impose the X-ray value at $r_{\rm in}$ because the X-rays originate within $\sim10\,R_g$ of the black hole (Section~\ref{sec:introduction}). The Thomson scattering optical depth of the outer mm-emitting region is then a prediction of the model rather than an input. 
For the spherical geometry, $\tau_{\rm T}$ is the radial optical depth through the corona, $\tau_{\rm T}=\sigma_{\rm T}\int_{r_{\rm in}}^{r_{\rm out}}n_{\rm th}(r)\,dr$, which with Equation~(\ref{eq:n_profile}) gives
\begin{equation}
    n_{\rm th,0}=\frac{\tau_{\rm T}(1-w_n)}{\sigma_{\rm T}\,r_{\rm in}\left[\left(r_{\rm out}/r_{\rm in}\right)^{1-w_n}-1\right]}\label{eq:n0_sph}
\end{equation}
for $w_n\neq1$ and $n_{\rm th,0}=\tau_{\rm T}/[\sigma_{\rm T}r_{\rm in}\ln(r_{\rm out}/r_{\rm in})]$ for $w_n=1$.

\subsection{Electron Energy Distribution}\label{sec:electron_distribution}
We consider a hybrid plasma of thermal and non-thermal electrons, as suggested by previous studies \citep{McConnell2000,Fabian2017,Inoue2019,Venselaar2026}. The thermal electrons follow a relativistic Maxwell--J\"uttner distribution with the local temperature $\theta_e(r)$ and density $n_{\rm th}(r)$. The non-thermal electrons follow a power law, $N_{\rm pl}(r,\gamma)\,d\gamma=C(r)\,\gamma^{-p}\,d\gamma$, between $\gamma_{\min}=1$ and $\gamma_{\max}=10^{4}$, where $\gamma$ is the Lorentz factor and $p$ is the power-law index; a larger $\gamma_{\max}$ has a negligible effect on the spectra considered here. The normalization $C(r)$ is set at each radius by the non-thermal energy fraction $\eta$, defined as the ratio of the non-thermal to the total electron energy density, so that $C(r)\propto[\eta/(1-\eta)]\,n_{\rm th}(r)\,\theta_e(r)$ up to a relativistic correction factor. The explicit forms of the distributions and of $C(r)$ are given in Appendix~\ref{app:coefficients}.

\subsection{Synchrotron Emission and Radiative Transfer}\label{sec:synchrotron_emission}

We assume a randomly oriented magnetic field and compute the synchrotron emissivity $j_\nu(r)$ and absorption coefficient $\alpha_\nu(r)$ of both electron populations at each radius. The thermal contribution is obtained by integrating the angle-averaged single-electron emissivity over the Maxwell--J\"uttner distribution, with the absorption coefficient given by Kirchhoff's law. The non-thermal contribution follows the standard results for a power-law distribution \citep{Longair2011}; in particular, the non-thermal absorption coefficient takes the form
\begin{equation}
    \alpha_{\nu,\rm pl}(r)=A_\alpha(p)\,\kappa(r)\,B(r)^{(p+2)/2}\,\nu^{-(p+4)/2},\label{eq:absorption}
\end{equation}
where $\kappa(r)\propto C(r)$ is the normalization of the power-law distribution expressed in terms of the electron energy and $A_\alpha(p)$ depends only on $p$. This scaling determines how the local SSA frequency varies with radius and is the basis of the SSA-superposition model in Section~\ref{sec:analytic_model}. The full expressions for $j_\nu$, $\alpha_\nu$, $\kappa(r)$, and $A_\alpha(p)$ are given in Appendix~\ref{app:coefficients}. The source function is $S_\nu(r)=j_\nu(r)/\alpha_\nu(r)$.

For the cylindrical and sandwich geometries, each annulus is treated as a plane-parallel slab with vertical optical depth
\begin{equation}
    \tau_{\rm cyl}(r)=\alpha_\nu(r)\,H_{\rm cyl},\qquad
    \tau_{\rm san}(r)=\alpha_\nu(r)\,H_{\rm san}(r),\label{eq:tau_slab}
\end{equation}
and the observed flux density is obtained by integrating the intensity emerging along the line of sight over the projected area of the corona,
\begin{align}
    F_{\nu,\rm cyl}&=\frac{2\pi\cos\phi}{D^2}\int_{r_{\rm in}}^{r_{\rm out}}dr\,r\,S_\nu(r)\left[1-\exp\left\{-\frac{\tau_{\rm cyl}(r)}{\cos\phi}\right\}\right],\label{eq:cylindrical}\\
    F_{\nu,\rm san}&=\frac{2\pi\cos\phi}{D^2}\int_{r_{\rm in}}^{r_{\rm out}}dr\,r\,S_\nu(r)\left[1-\exp\left\{-\frac{\tau_{\rm san}(r)}{\cos\phi}\right\}\right],\label{eq:sandwich}
\end{align}
where $D$ is the distance to the source. In the optically thin limit, these expressions reduce to $F_\nu=D^{-2}\int j_\nu\,dV$, independent of $\phi$, whereas in the optically thick limit the flux is the source function times the projected area and scales as $\cos\phi$. Because $S_\nu$ does not depend on the electron density and $\tau_{\rm cyl}\propto n_{\rm th,0}H_{\rm cyl}$, Equation~(\ref{eq:cylindrical}) depends on $H_{\rm cyl}$ only through the product $n_{\rm th,0}H_{\rm cyl}=\tau_{\rm T}/\sigma_{\rm T}$ fixed by Equation~(\ref{eq:n0_slab}), so that $H_{\rm cyl}$ is not an independent parameter once $\tau_{\rm T}$ is specified. The slab treatment neglects the radial variation along the inclined line of sight, which is valid for $H\tan\phi\ll r$; this fails only in the innermost annuli of the cylindrical corona, which contribute little to the mm flux.

For the spherical geometry, each shell radiates isotropically, and the fraction of its emission that escapes the corona is obtained by averaging the attenuation over all photon directions,
\begin{multline}
    F_{\nu,\rm sph}=\frac{4\pi}{D^2}\int_{r_{\rm in}}^{r_{\rm out}}dr\,r^2\,
    j_\nu(r)\,P_{\rm esc}(r),\\
    \quad P_{\rm esc}(r)=\frac{1}{2}\int_{-1}^{1}d\mu\,
    \exp\{-\tau_\nu(r,\mu)\},\label{eq:spherical}
\end{multline}
where $\mu$ is the cosine of the angle between the photon direction and the radial direction, and $\tau_\nu(r,\mu)=\int_0^{s_{\rm exit}}\alpha_\nu(r')\,ds$ is the optical depth from radius $r$ to the outer boundary along that direction, with $r'=(r^2+s^2+2rs\mu)^{1/2}$, $s_{\rm exit}=-r\mu+[r_{\rm out}^2-r^2(1-\mu^2)]^{1/2}$, and $\alpha_\nu=0$ for $r'<r_{\rm in}$. In the optically thin limit, $P_{\rm esc}\to1$ and $F_\nu=D^{-2}\int j_\nu\,dV$, as for the slab geometries, whereas in the optically thick limit only photons emitted outward near the surface escape, and $F_\nu=\pi r_{\rm out}^2S_\nu(r_{\rm out})/D^2$.

\begin{figure}
  \centering
  \includegraphics[width=0.4\textwidth]{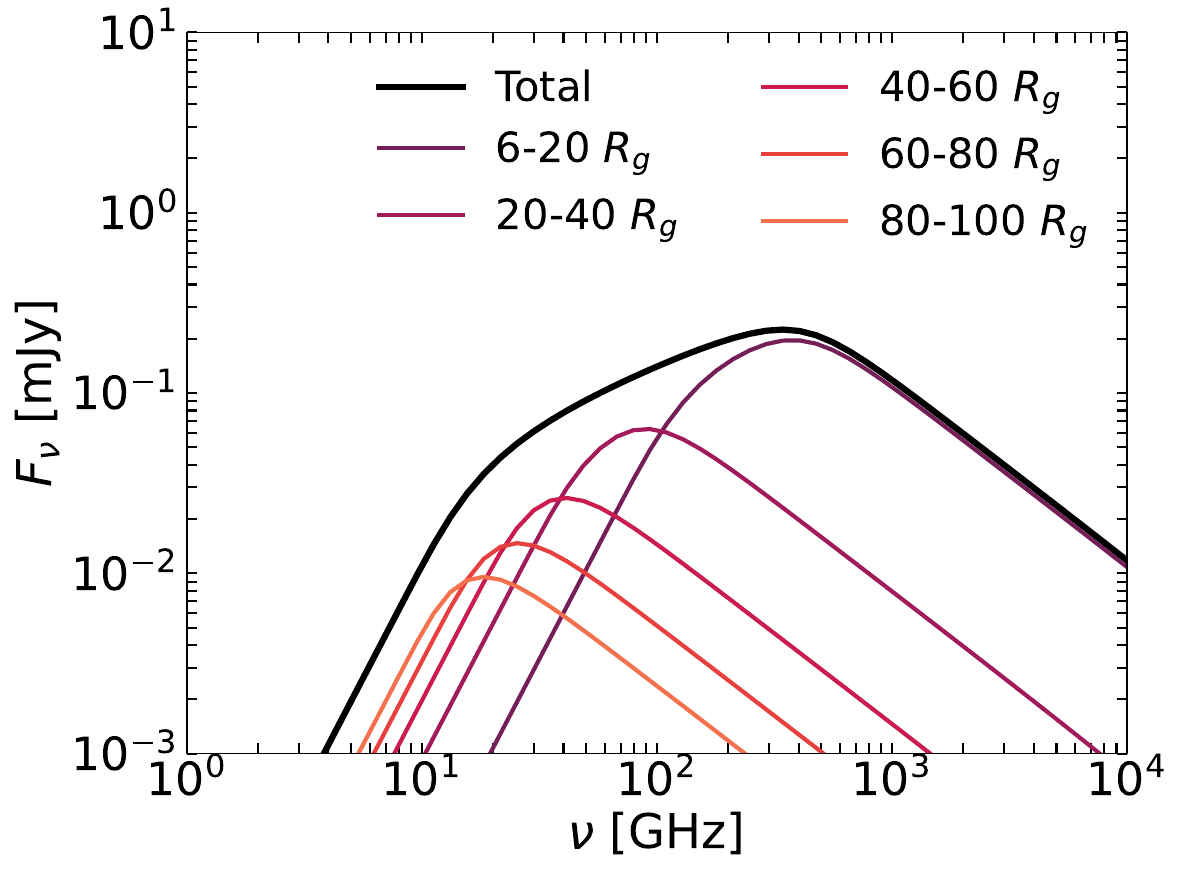} 
  \caption{Synchrotron self-absorbed spectrum of the cylindrical model for the fiducial parameters in Table~\ref{tab:fiducial}. The black solid line shows the total coronal emission, and the colored lines the contributions from the radial ranges 6 to 20, 20 to 40, 40 to 60, 60 to 80, and 80 to 100~$R_g$. The radial ranges are for illustration only and do not represent discrete shells.}
  \label{fig:slab_r}
\end{figure}

Figure~\ref{fig:slab_r} shows the spectrum of the cylindrical model for the fiducial parameters listed in Table~\ref{tab:fiducial}, decomposed into the contributions from five radial ranges. The SSA peak of each range shifts systematically toward lower frequencies with increasing radius, so that the total spectrum is a superposition of local SSA spectra peaking at different frequencies. This property of the radially structured corona underlies the results of the following sections.

\begin{deluxetable}{lcc}
\tablecaption{Fiducial model parameters.\label{tab:fiducial}}
\tablewidth{0pt}
\tablehead{
\colhead{Parameter} & \colhead{Value} & \colhead{Reference}
}
\startdata
$M_{\rm BH}$    & $1.2\times10^{8}\,M_\odot$   & 1, 2 \\
$D$             & $69.3$~Mpc                   & 3 \\
$\phi$          & $30^\circ$                   & 4 \\
\hline
$p$             & $3$                          & \\
$B_0$           & $100$~G                      & \\
$T_{e,0}$       & $10^{8}$~K                   & \\
$n_{\rm th,0}$  & $10^{10}\,{\rm cm^{-3}}$     & \\
\hline
$w_B$           & $1$                          & \\
$w_T$           & $1$                          & \\
$w_n$           & $1$                          & \\
\hline
$H_{\rm cyl}$   & $10\,R_g$                    & \\
$h_{\rm san}$   & $0.2$                        & \\
$r_{\rm out}$   & $100\,R_g$                   & \\
\enddata
\tablecomments{Unless otherwise noted, the model spectra in Sections~\ref{sec:spectral_properties} and \ref{sec:analytic_model} also use these values. The black hole mass, distance, and inclination are those adopted for IC~4329A (Section~\ref{sec:ic4329a_setup}); the remaining parameters are illustrative and are not fitted. References: (1) \citet{Nikolajuk2004}; (2) \citet{Markowitz2009}; (3) \citet{Koss2022}; (4) \citet{Ingram2023}.}
\end{deluxetable}

\section{Properties of the Coronal Synchrotron Spectra}
\label{sec:spectral_properties}

\subsection{Dependence on the Radial Structure}
\label{sec:radial_dependence}

\begin{figure*}
  \centering
  \includegraphics[width=1.0\textwidth]{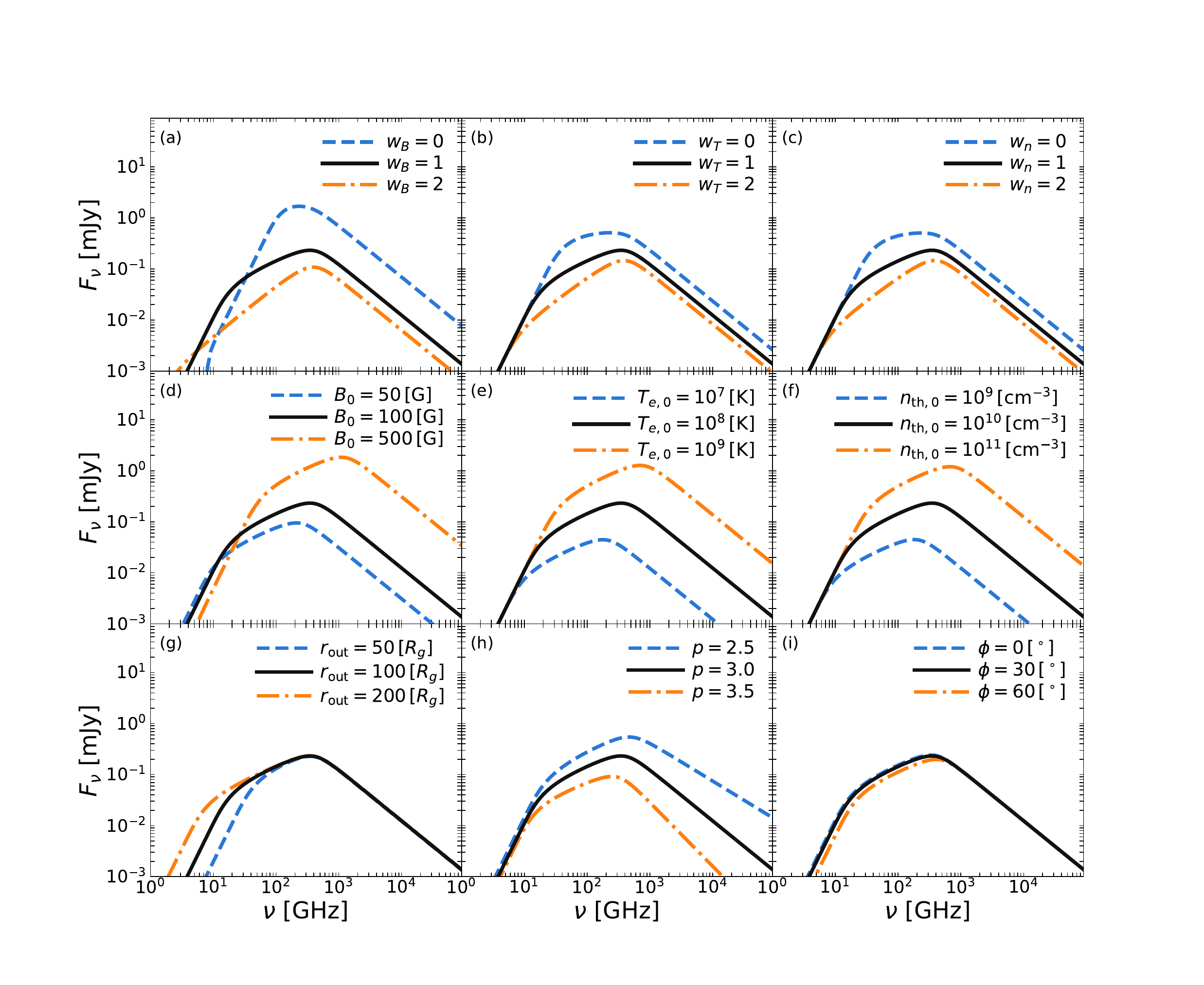}
  \caption{Dependence of the synchrotron spectrum of the cylindrical model on the model parameters, varied one at a time from the fiducial values in Table~\ref{tab:fiducial} (black solid lines; the blue dashed and orange dot-dashed lines show the smaller and larger values indicated in each panel). Top row: the radial indices of the magnetic field ($w_B$), electron temperature ($w_T$), and electron density ($w_n$). Middle row: the magnetic field strength ($B_0$), electron temperature ($T_{e,0}$), and thermal electron density ($n_{\rm th,0}$) at the inner radius. Bottom row: the outer radius ($r_{\rm out}$), the non-thermal electron index ($p$), and the inclination angle ($\phi$).}
  \label{fig:param_comp}
\end{figure*}

The superposition seen in Figure~\ref{fig:slab_r} is controlled by how the local SSA frequency varies with radius. For the non-thermal electrons, which dominate the mm emission, the SSA frequency of the annulus at radius $r$ is defined by $\tau_{\rm cyl}(r)/\cos\phi=1$ with Equation~(\ref{eq:absorption}),
\begin{equation}
    \nu_{\rm ssa}(r)^{(p+4)/2}=A_\alpha(p)\,\kappa(r)\,B(r)^{(p+2)/2}\,\frac{H_{\rm cyl}}{\cos\phi},\label{eq:nu_ssa}
\end{equation}
and since $\kappa\propto\xi(\theta_e)\,n_{\rm th}\,\theta_e$ (Appendix~\ref{app:coefficients}), it scales as
\begin{equation}
    \nu_{\rm ssa}\propto n_{\rm th}^{2/(p+4)}\,T_e^{2/(p+4)}\,B^{(p+2)/(p+4)}\left(\frac{H_{\rm cyl}}{\cos\phi}\right)^{2/(p+4)},\label{eq:nu_ssa_scaling}
\end{equation}
up to the weak temperature dependence of $\xi(\theta_e)$. With the power-law profiles of Equations~(\ref{eq:B_profile}) to (\ref{eq:n_profile}), the SSA frequency decreases outward as
\begin{equation}
    \nu_{\rm ssa}(r)\propto r^{-q},\qquad
    q=\frac{2}{p+4}\left[w_n+w_T+\frac{p+2}{2}\,w_B\right],\label{eq:q_general}
\end{equation}
so that the annuli radiate one-zone SSA spectra whose peak frequencies are spread over a factor $(r_{\rm out}/r_{\rm in})^{q}$. The field index enters $q$ with a weight $(p+2)/2$ (2.5 for $p=3$) relative to $w_n$ and $w_T$, so $w_B$ has the largest effect on the spectral shape, although $w_n$ and $w_T$ also contribute.

Figure~\ref{fig:param_comp} shows how each parameter shapes the spectrum. A uniform field ($w_B=0$; panel a) concentrates the local SSA frequencies and recovers a one-zone-like spectrum with a sharp turnover and a high peak, whereas a larger $w_B$ spreads them and produces a broader spectrum with a lower peak and a flatter slope. The temperature and density indices (panels b and c) act in the same direction but more weakly: $w=0$ sharpens the low-frequency rise, while larger values mainly lower the normalization. The inner-radius normalizations $B_0$, $T_{e,0}$, and $n_{\rm th,0}$ (panels d to f) shift the turnover frequency according to Equation~(\ref{eq:nu_ssa_scaling}) and change the overall flux. The outer radius $r_{\rm out}$ (panel g) affects only the low-frequency side, since the outermost annuli have the lowest SSA frequencies. The non-thermal index $p$ (panel h) sets the optically thin slope, $F_\nu\propto\nu^{-(p-1)/2}$, and also affects the slope at intermediate frequencies, where optically thin emission from inner annuli overlaps that from outer annuli. The inclination $\phi$ (panel i) lowers the optically thick flux by $\cos\phi$ and shifts the local SSA frequencies by $(\cos\phi)^{-2/(p+4)}$; the effect is small.

The contrast with a uniform one-zone corona is the central point. In a one-zone model, the spectral slope above the turnover is fixed by $p$ alone, so the observed range of mm slopes requires a correspondingly wide range of $p$ (Section~\ref{sec:introduction}). The slope between $\nu_{\rm ssa}(r_{\rm out})$ and $\nu_{\rm ssa}(r_{\rm in})$ can thus be set by the radial profiles through $q$; above $\nu_{\rm ssa}(r_{\rm in})$, where all annuli are optically thin, it returns to the one-zone value $-(p-1)/2$. The spectrum can therefore be described directly in terms of the distribution of SSA frequencies rather than through the full radial integration, which is the approach developed in Section~\ref{sec:analytic_model}.

\subsection{Dependence on the Coronal Geometry}
\label{sec:geometry_comp}

\begin{figure}
  \centering
  \includegraphics[width=0.4\textwidth]{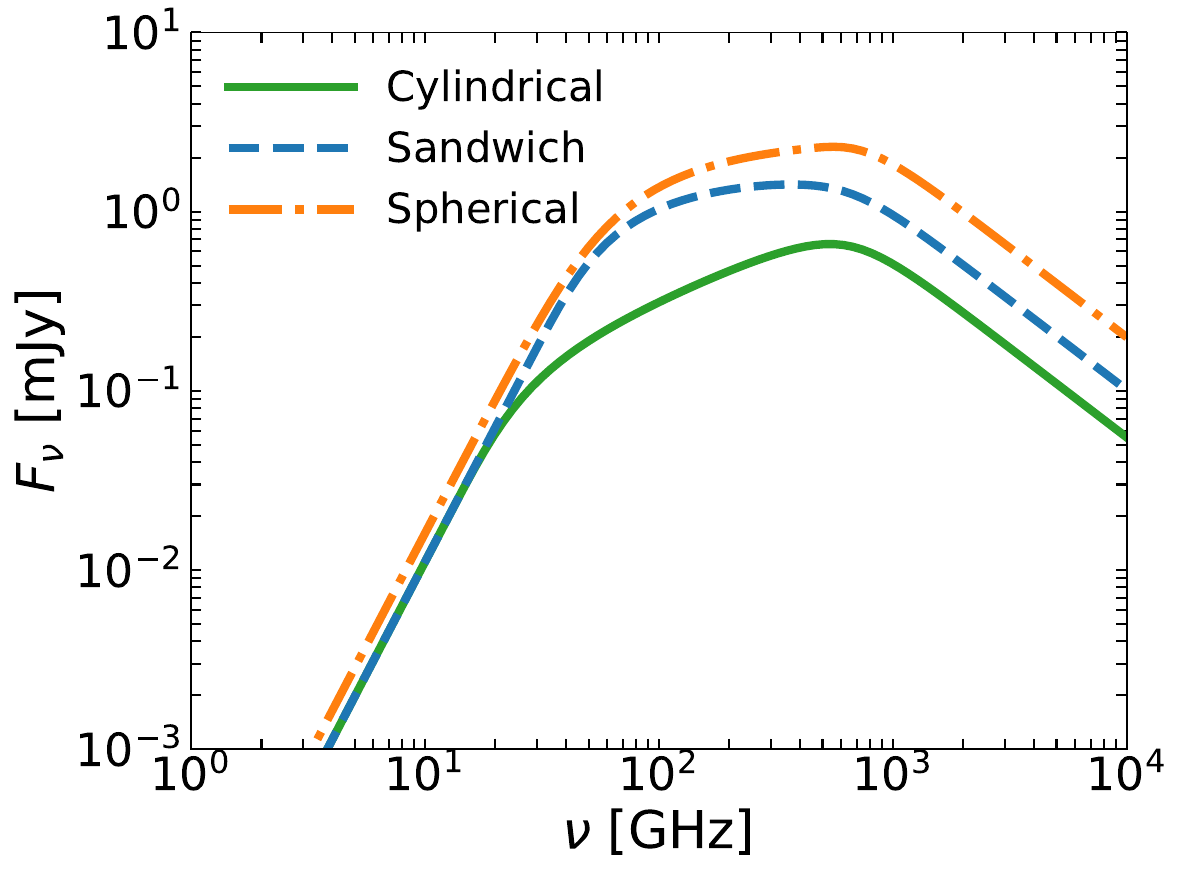}
  \caption{Synchrotron spectra of the spherical (orange), sandwich (blue), and cylindrical (green) coronae for the fiducial radial profiles of Table~\ref{tab:fiducial}. The density normalization $n_{\rm th,0}$ of each geometry is set from the X-ray Thomson optical depth and electron temperature of IC~4329A derived for the corresponding Comptonization geometry \citep{Brenneman2014}, as in the fits of Section~\ref{sec:ic4329a}.}
  \label{fig:geo}
\end{figure}

Figure~\ref{fig:geo} compares the three geometries for the same radial indices, with $h_{\rm san}=0.2$ for the sandwich corona. The comparison is anchored to the X-ray data rather than to a common density: for each geometry, $n_{\rm th,0}$ is set from the Thomson optical depth and electron temperature that \citet{Brenneman2014} derived for the corresponding Comptonization geometry of IC~4329A (Section~\ref{sec:ic4329a_setup}).

All three spectra follow $F_\nu\propto\nu^{5/2}$ below $\sim20$~GHz, where every annulus is optically thick and the flux is the source function integrated over the projected area (Appendix~\ref{app:powerlaw}). The source function of the non-thermal electrons, which dominate this segment, depends on $B$ and $p$ but not on the electron density (Equation~\ref{eq:A_S}). Since the three models share $B(r)$, $p$, and $r_{\rm out}$, their spectra nearly coincide there, differing only by the factor $\cos\phi$ of the slab geometries.

The geometries differ between $\nu_{\rm ssa}(r_{\rm out})$ and $\nu_{\rm ssa}(r_{\rm in})$, where the flux at each frequency comes mainly from the annuli whose local SSA frequency matches it. For the slab geometries, the density enters only through the local vertical optical depth, which scales as $r^{-w_n}$ in the cylindrical and $r^{1-w_n}$ in the sandwich corona (Section~\ref{sec:geometry}). The two share $\tau_{\rm T}$ and hence $\nu_{\rm ssa}$ at $r_{\rm in}$. In the sandwich corona, however, the outer annuli are optically thicker, so $\nu_{\rm ssa}(r_{\rm out})$ is higher. Its spectrum is therefore brighter and flatter between $\nu_{\rm ssa}(r_{\rm out})$ and the turnover. The spherical corona, which likewise weights the outer annuli more strongly, behaves similarly and is the brightest. Above $\nu_{\rm ssa}(r_{\rm in})$, all annuli are optically thin and the spectra approach the common slope $-(p-1)/2$.

The radial indices alone do not determine the spectral shape; the geometry-dependent weighting of the annuli also matters, and fitting data under a wrong geometry would bias the inferred coronal parameters. We quantify this systematic effect for IC~4329A in Section~\ref{sec:discussion}.

\section{SSA-superposition Model of the Coronal Synchrotron Spectrum}\label{sec:analytic_model}

\subsection{SSA-based Spectral Representation}\label{sec:analytic_representation}

Section~\ref{sec:spectral_properties} showed that the mm spectrum of a radially structured corona is a superposition of one-zone SSA spectra whose shape is governed by the distribution of local SSA frequencies. We now construct an SSA-superposition model that parameterizes this distribution directly, and refer to the model of Section~\ref{sec:numerical_model} as the full model. Unlike the full model, the SSA-superposition model avoids the integrals over the electron energy distribution and replaces the radial integration with a single integral over SSA frequencies, which reduces the cost of parameter estimation by orders of magnitude (Section~\ref{sec:systematics}), and its parameters map onto the physical coronal properties in closed form (Section~\ref{sec:analytic_physical_parameters}). We formulate it for the cylindrical geometry, where the path length through each annulus is constant ($H_{\rm cyl}/\cos\phi$); the sandwich and spherical geometries are treated only with the full model.

Two simplifications are made relative to the full model. First, only the non-thermal electrons are retained, since they dominate the mm emission. Second, the relativistic correction factor $\xi(\theta_e)$ (Equation~\ref{eq:xi}) depends on radius through $\theta_e(r)$. We therefore evaluate it at the inner-radius temperature, so that $\kappa(r)$ is a pure power law,
\begin{equation}
    \kappa(r)=\kappa_0\left(\frac{r}{r_{\rm in}}\right)^{-(w_n+w_T)},
    \label{eq:kappa_r}
\end{equation}
where 
\begin{equation}
    \kappa_0=\frac{(m_ec^2)^{p-1}\,\eta\,\xi(\theta_{e,0})\,n_{\rm th,0}\,\theta_{e,0}}{(1-\eta)\mathcal{J}_p}.
\end{equation} 
This is exact for $w_T=0$, the case adopted in the fits of Section~\ref{sec:ic4329a}. Since $\xi(\theta_e)$ varies between 1.5 (the non-relativistic limit, $\theta_e\to0$) and 3 (the ultra-relativistic limit, $\theta_e\to\infty$) for any $\theta_e$, this introduces only a modest error in $\kappa(r)$, even for $w_T=1$.
With $n_{\rm th,0}$ given by Equation~(\ref{eq:n0_slab}), the combination that enters the optical depth is $\kappa_0H_{\rm cyl}=(m_ec^2)^{p-1}\eta\,\xi(\theta_{e,0})\theta_{e,0}\tau_{\rm T}/[(1-\eta)\sigma_{\rm T}\mathcal{J}_p]$, which depends on $\tau_{\rm T}$ but not on $H_{\rm cyl}$.

\begin{figure}
  \centering
  \includegraphics[width=0.4\textwidth]{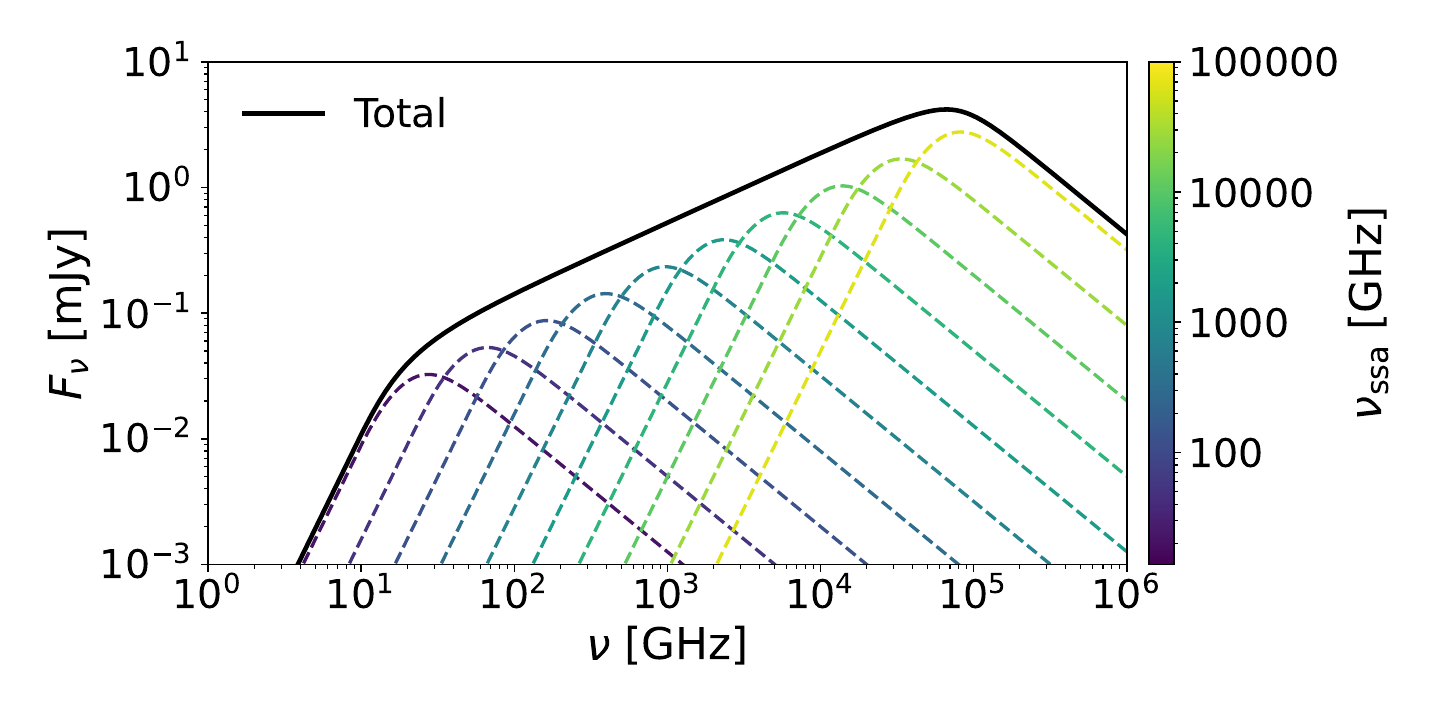}
  \caption{Decomposition of the analytical spectrum (Equation~\ref{eq:F_analy}) into the contributions of ten logarithmically spaced sub-ranges of $\nu_{\rm ssa}$ (colored dashed lines; the color bar gives $\nu_{\rm ssa}$), which sum to the total spectrum (black). The illustrative parameters are $a=-2.5$, $\nu_{\rm out}=50$~GHz, $p=3$, and $\nu_{\rm cutoff}=100$~THz, with $f_{\rm out}=1$~mJy.}
  \label{fig:ssashift}
\end{figure}

With the closed-form power-law coefficients of Appendix~\ref{app:powerlaw}, the source function of each annulus is $S_\nu(r)=A_S(p)\,B(r)^{-1/2}\nu^{5/2}$, its optical depth along the line of sight is $\tau_\nu(r)/\cos\phi=(\nu/\nu_{\rm ssa}(r))^{-(p+4)/2}$ with $\nu_{\rm ssa}(r)$ given by Equation~(\ref{eq:nu_ssa}), and the emergent intensity is
\begin{multline}
    I_\nu(r)=A_S(p)\,B(r)^{-1/2}\,\nu^{5/2}\\
    \times\left[1-\exp\left\{-\left(\frac{\nu}{\nu_{\rm ssa}(r)}\right)^{-(p+4)/2}\right\}\right].\label{eq:Inu_onezone}
\end{multline}
Substituting Equation~(\ref{eq:Inu_onezone}) into Equation~(\ref{eq:cylindrical}) and changing the integration variable from $r$ to $\nu_{\rm ssa}$ with Equation~(\ref{eq:q_general}), $d\ln\nu_{\rm ssa}=-q\,d\ln r$, gives the total spectrum as an integral over the SSA frequencies of the annuli,
\begin{multline}
    F_{\nu,\rm ana}=
    \int_{\nu_{\rm out}}^{\nu_{\rm cutoff}}
    F_0(\nu_{\rm ssa})\,\nu^{5/2}\\
    \times\left[1-\exp\left\{-\left(\frac{\nu}{\nu_{\rm ssa}}\right)^{-(p+4)/2}\right\}\right]d\ln\nu_{\rm ssa},
    \label{eq:F_analy}
\end{multline}
where $\nu_{\rm out}\equiv\nu_{\rm ssa}(r_{\rm out})$ is the lowest SSA frequency, set by the outer edge of the corona, and the normalization of the annulus with SSA frequency $\nu_{\rm ssa}$ is
\begin{equation}
    F_0(\nu_{\rm ssa})=\frac{2\pi\cos\phi}{q\,D^2}\,r^2A_S(p)\,B(r)^{-1/2}\bigg|_{r=r(\nu_{\rm ssa})}.\label{eq:F0_def}
\end{equation}
Because $r^2B(r)^{-1/2}\propto r^{2+w_B/2}$ and $r\propto\nu_{\rm ssa}^{-1/q}$, this normalization is itself a power law in $\nu_{\rm ssa}$,
\begin{equation}
    F_0(\nu_{\rm ssa})=F_{\rm out}\left(\frac{\nu_{\rm ssa}}{\nu_{\rm out}}\right)^{a},\qquad
    a=-\frac{2+w_B/2}{q},\label{eq:a_general}
\end{equation}
where $F_{\rm out}$ is the normalization of the outermost annulus.
The construction so far is general in $(w_B,w_n,w_T)$. Because the spectrum is characterized by only three parameters, $(a,\nu_{\rm out},f_{\rm out})$ at fixed $p$, the inverse mapping to the physical parameters requires the radial indices to be tied together, which we do in Section~\ref{sec:analytic_physical_parameters}. The index $a$ controls how the contributions of the inner annuli, which peak at higher frequencies, compare with that of the outer edge. A steeply negative $a$ concentrates the flux near $\nu_{\rm out}$, whereas $a$ closer to zero spreads it over a wide range of frequencies (Figure~\ref{fig:ssashift}). Evaluating Equation~(\ref{eq:F_analy}) for $\nu_{\rm out} \ll \nu \ll \nu_{\rm ssa}(r_{\rm in})$ gives $F_\nu \propto \nu^{-\alpha}$ with $\alpha = \min[-(5/2 + a),\,(p-1)/2]$: the radial structure flattens the spectrum below the optically thin one-zone slope only when $a > -(p+4)/2$, and otherwise the outermost annuli dominate. Equation~(\ref{eq:F_analy}) is thus Equation~(\ref{eq:cylindrical}) rewritten in terms of the SSA-frequency distribution. The approximation lies entirely in the closed-form coefficients and in the neglect of the thermal electrons, and its accuracy is quantified in Section~\ref{sec:accuracy}.

The upper limit $\nu_{\rm cutoff}$ of the integration corresponds physically to the SSA frequency at the inner edge, $\nu_{\rm ssa}(r_{\rm in})=\nu_{\rm out}(r_{\rm out}/r_{\rm in})^{q}$. Because the data considered in this paper extend only to $\sim230$~GHz, above which thermal dust emission from the host galaxy begins to contribute \citep{Inoue2019}, this high-frequency turnover is not constrained, and we fix $\nu_{\rm cutoff}=100$~THz, effectively infinity, so that the fit is driven by the low-frequency turnover and the spectral slope. For the steep values of $a$ found in the fits (Section~\ref{sec:ic4329a}), the contribution from $\nu_{\rm ssa}>\nu_{\rm ssa}(r_{\rm in})$, which corresponds to fictitious annuli inside $r_{\rm in}$, is suppressed as $(\nu_{\rm ssa}/\nu_{\rm out})^{a}$ and does not affect the results. The implied $\nu_{\rm ssa}(r_{\rm in})$ of each fit is reported in Section~\ref{sec:ic4329a}. In practice we parameterize the spectrum by $(a,\nu_{\rm out},f_{\rm out},p)$, where
\begin{equation}
    f_{\rm out}\equiv F_{\rm out}\,\nu_{\rm out}^{5/2}\left(1-e^{-1}\right)\label{eq:fout_def}
\end{equation}
is the flux density contributed at $\nu=\nu_{\rm out}$ by the outermost annulus per unit logarithmic interval of $\nu_{\rm ssa}$, expressed in mJy; in cgs units, $F_{\rm out}=10^{-26}f_{\rm out}/[\nu_{\rm out}^{5/2}(1-e^{-1})]$ with $f_{\rm out}$ in mJy and $\nu_{\rm out}$ in Hz. In the fits of Section~\ref{sec:ic4329a}, $a$ is replaced by the radial index $w$ through the one-to-one relation of Section~\ref{sec:analytic_physical_parameters}, so that the full model and SSA-superposition model share the same parameter and prior.

Figure~\ref{fig:ssashift} illustrates the construction of the SSA-superposition model. Each sub-range of $\nu_{\rm ssa}$ reproduces only a local piece of the spectrum, and the smooth total arises from the overlap of the broad wings of neighboring one-zone spectra. This is the analytical counterpart of the radius-dependent SSA shift seen directly in the full model (Figure~\ref{fig:slab_r}).

\subsection{Connection to Physical Coronal Parameters}\label{sec:analytic_physical_parameters}

The fitted parameters $(a,\nu_{\rm out},f_{\rm out})$ map onto the radial index, the outer radius, and the field normalization of the corona. For the profiles adopted in the fits, the magnetic field and the density share a common index and the temperature is set to be constant,
\begin{equation}
    w_B=w_n\equiv w,\qquad w_T=0,\label{eq:w_condition}
\end{equation}
for which Equation~(\ref{eq:q_general}) gives $q=w$ and Equation~(\ref{eq:a_general}) reduces to
\begin{equation}
    a=-\frac{2}{w}-\frac{1}{2},\qquad\text{i.e.,}\qquad w=-2\left(a+\frac{1}{2}\right)^{-1}.\label{eq:w_from_a}
\end{equation}
The fitted index $a$ therefore directly constrains the radial gradient of the magnetic field and electron density. Because the relation is one to one, we sample $w$ rather than $a$ in the fits of Section~\ref{sec:ic4329a}, which also allows the same prior to be used for the full and SSA-superposition models.

The outer radius follows from the normalization of the outermost annulus, Equation~(\ref{eq:F0_def}) at $r=r_{\rm out}$, combined with the SSA condition there, Equation~(\ref{eq:nu_ssa}) with $\nu_{\rm ssa}(r_{\rm out})=\nu_{\rm out}$. Eliminating $B(r_{\rm out})$ gives
\begin{equation}
\begin{split}
    r_{\rm out}
    &=\Bigg[\frac{w\,D^2F_{\rm out}}{2\pi A_S(p)\cos\phi}\\
    &\times\left\{A_\alpha(p)\,\kappa_0\,r_{\rm in}^{w}\,\nu_{\rm out}^{-(p+4)/2}\,\frac{H_{\rm cyl}}{\cos\phi}\right\}^{-\frac{1}{p+2}}\Bigg]^{\frac{1}{2-w/(p+2)}},
\end{split}
\label{eq:rout_analytic}
\end{equation}
where $F_{\rm out}$ is expressed in cgs units through Equation~(\ref{eq:fout_def}) and $\kappa_0H_{\rm cyl}$ is fixed by $\tau_{\rm T}$ as noted above. The magnetic field at the outer edge and at the inner radius then follow from the SSA condition and the power-law profile,
\begin{align}
    B(r_{\rm out})&=\left[A_\alpha(p)\,\kappa_0\left(\frac{r_{\rm out}}{r_{\rm in}}\right)^{-w}\nu_{\rm out}^{-(p+4)/2}\,\frac{H_{\rm cyl}}{\cos\phi}\right]^{-2/(p+2)},\label{eq:Bout_analytic}\\
    B_0&=B(r_{\rm out})\left(\frac{r_{\rm out}}{r_{\rm in}}\right)^{w},\label{eq:B0_analytic}
\end{align}
and the SSA frequency at the inner edge is $\nu_{\rm ssa}(r_{\rm in})=\nu_{\rm out}(r_{\rm out}/r_{\rm in})^{w}$. Equations~(\ref{eq:w_from_a}), (\ref{eq:rout_analytic}), and (\ref{eq:B0_analytic}) provide the mapping from $(a,\nu_{\rm out},f_{\rm out})$ to $(w,r_{\rm out},B_0)$ for given $p$, $\tau_{\rm T}$, $\theta_{e,0}$, $\eta$, $M_{\rm BH}$, $D$, and $\phi$.

\subsection{Accuracy of the SSA-superposition Model}\label{sec:accuracy}

\begin{figure}
  \centering
  \includegraphics[width=0.4\textwidth]{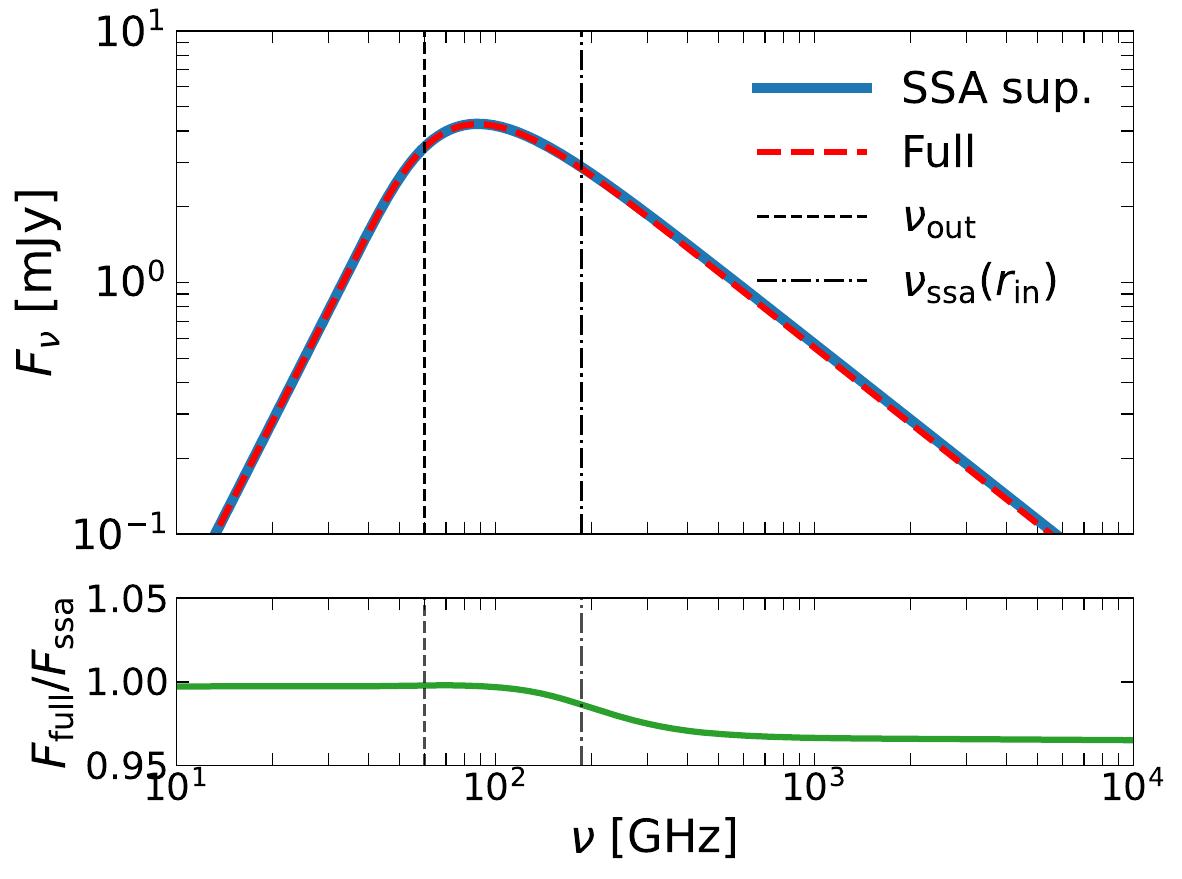}
  \caption{Comparison of the SSA-superposition and full models for the same physical parameters ($w=0.33$, $B_0=13$~G, $n_{\rm th,0}=3.2\times10^{9}\,{\rm cm^{-3}}$, $r_{\rm out}=180\,R_g$; the other parameters are those of the cylindrical fit to IC~4329A in Section~\ref{sec:ic4329a_setup}). Top: the two spectra (SSA-superposition $F_{\rm ssa}$, blue; Full $F_{\rm full}$, red). The black dashed and dash-dotted lines mark $\nu_{\rm out}=60$~GHz and $\nu_{\rm ssa}(r_{\rm in})=190$~GHz. The SSA integration extends to $\nu_{\rm cutoff}=100$~THz. Bottom: the ratio $F_{\rm full}/F_{\rm ssa}$.}
  \label{fig:comp_2model}
\end{figure}

We test the SSA-superposition model against the full calculation for the cylindrical geometry in two ways: a direct comparison of the spectra for identical physical parameters, and a recovery test in which the SSA-superposition model is fitted to synthetic full-model spectra and the recovered parameters are compared with the input. In both tests the full model satisfies Equation~(\ref{eq:w_condition}), and the fixed parameters are those of the cylindrical fit to IC~4329A (Section~\ref{sec:ic4329a_setup}), with the black hole mass, distance, and inclination of Table~\ref{tab:fiducial}.

For the spectral comparison, we specify $a=-6.5$, $\nu_{\rm out}=60$~GHz, and $f_{\rm out}=18$~mJy, with $\nu_{\rm cutoff}=100$~THz as in the fits, convert them into the physical parameters with the relations of Section~\ref{sec:analytic_physical_parameters}, and use these as input to the full model. Figure~\ref{fig:comp_2model} compares the resulting spectra. They agree closely in the location of the turnover and in the optically thin slope. A deviation of a few percent appears above $\nu_{\rm ssa}(r_{\rm in})=190$~GHz, where the SSA integration continues to $\nu_{\rm cutoff}$ through fictitious annuli inside $r_{\rm in}$ that the full model does not contain. Overall, the two models agree to within 3.5\% from 1 to $10^{4}$~GHz.

For the recovery test, we generated full-model spectra for three combinations of $(w,B_0,r_{\rm out})$ spanning $w=0.3$ to 1.0, $B_0=10$ to 80~G, and $r_{\rm out}=100$ to 200~$R_g$, and fitted the SSA-superposition model to each below 300~GHz with $\nu_{\rm cutoff}=100$~THz. The best-fit $(w,\nu_{\rm out},f_{\rm out})$ were then converted back into physical quantities (Table~\ref{tab:mock_recovery}). For Cases 1 and 3, $w$, $B_0$, and $r_{\rm out}$ are recovered to within 10\%, and $\nu_{\rm out}$ and the implied $\nu_{\rm ssa}(r_{\rm in})$ to within 7\%. Case 2 shows larger deviations, with $w$ and $B_0$ both underestimated (by 36\% and 43\%, respectively). This case has the highest $\nu_{\rm out}$ (120~GHz), so the fitted band covers only a factor of $\sim2.5$ in frequency above $\nu_{\rm out}$, where the spectrum constrains $w$. The recovery is therefore reliable when the fitted band extends well above $\nu_{\rm out}$.

\begin{deluxetable*}{lccc}
\tablecaption{Recovery of the physical parameters from SSA-superposition fits to synthetic full-model spectra.\label{tab:mock_recovery}}
\tablewidth{0pt}
\tablehead{
\colhead{Parameter (input $\to$ recovered)} & \colhead{Case 1} & \colhead{Case 2} & \colhead{Case 3}
}
\startdata
$w$                          & $0.30\to0.27\ (0.913)$   & $0.40\to0.26\ (0.645)$   & $1.00\to0.97\ (0.971)$ \\
$B_0$ [G]                    & $10.0\to9.15\ (0.915)$   & $50.0\to28.69\ (0.574)$  & $80.0\to72.38\ (0.905)$ \\
$r_{\rm out}$ [$R_g$]        & $100.0\to99.30\ (0.993)$ & $200.0\to184.24\ (0.921)$& $100.0\to98.64\ (0.986)$ \\
\hline
$\nu_{\rm out}$ [GHz]        & $66.5\to67.3\ (1.012)$   & $120.0\to136.0\ (1.133)$ & $41.0\to42.0\ (1.024)$ \\
$\nu_{\rm ssa}(r_{\rm in})$ [GHz] & $155.0\to145.0\ (0.935)$ & $488.0\to328.0\ (0.672)$ & $683.0\to636.0\ (0.931)$ \\
\enddata
\tablecomments{The first number in each entry is the value used to generate the synthetic spectrum and the second the value recovered from the SSA-superposition fit, with their ratio in parentheses. $\nu_{\rm out}$ and $\nu_{\rm ssa}(r_{\rm in})$ are derived from $(w,B_0,r_{\rm out})$ through Equation~(\ref{eq:nu_ssa}) for the input and from the fitted parameters for the recovered values. The fixed parameters are those of Section~\ref{sec:accuracy}, and $\nu_{\rm cutoff}=100$~THz in all fits.}
\end{deluxetable*}

\section{Application to IC~4329A}
\label{sec:ic4329a}

\subsection{Target Source and Model Setup}
\label{sec:ic4329a_setup}

We apply the model to the nearby radio-quiet Seyfert 1.2 galaxy IC~4329A, which hosts a black hole with a mass of $M_{\rm BH}=1.2\times10^{8}\,M_\odot$ \citep{Nikolajuk2004,Markowitz2009}. Its redshift of $z=0.01598$ \citep{Koss2022} corresponds to a luminosity distance of $69.3$\,Mpc. It is one of the brightest X-ray Seyfert galaxies and has been extensively studied as a representative AGN corona source \citep[e.g.,][]{Brenneman2014}. As a Seyfert 1.2, it is viewed at a relatively low inclination, and we adopt $\phi=30^\circ$ for the slab-like geometries, consistent with $i<39^\circ$ (99\% confidence) inferred from relativistic reflection \citep{Ingram2023}. The coronal magnetic field of IC~4329A was previously estimated with a one-zone model by \citet{Inoue2018}, who combined their ALMA measurements with a re-analysis of archival VLA and ATCA data. We adopt the same data set and the same treatment of the contaminating jet and star-formation emission, so that the effect of the radial structure can be isolated.

To reduce parameter degeneracies, several coronal parameters are fixed. The Thomson optical depth and the electron temperature at the inner radius are fixed to the values obtained from the joint \textit{NuSTAR}/\textit{Suzaku} analysis of \citet{Brenneman2014}, adopting, for each geometry, the value derived under the corresponding Comptonization geometry: $\tau_{\rm T}=2.34$ and $kT_{e,0}=50$~keV for the spherical corona, and $\tau_{\rm T}=0.68$ and $kT_{e,0}=61$~keV for the cylindrical and sandwich coronae. These values were derived assuming a uniform corona and are imposed at $r_{\rm in}$, where the X-rays are produced (Section~\ref{sec:geometry}); a self-consistent joint modeling of the X-ray and radio data is left for future work. The non-thermal energy fraction is fixed to $\eta=0.04$ following \citet{Inoue2018}, a value inferred from the cosmic MeV gamma-ray background \citep{Inoue2008}; X-ray observations place only a weak upper limit of $\eta<0.3$ \citep{Fabian2017}, and the coronal cosmic-ray energy budget is bounded independently by the plasma beta \citep{Inoue2024PASJ...76..996I}. The half-thickness of the cylindrical corona, $H_{\rm cyl}=0.1\,r_{\rm out}$, does not affect the spectrum once $\tau_{\rm T}$ is fixed (Section~\ref{sec:synchrotron_emission}), and the aspect ratio of the sandwich corona is fixed to $h_{\rm san}=0.2$ because it is degenerate with $n_{\rm th,0}$. Finally, we assume a constant electron temperature, $w_T=0$, motivated by the decoupling of electrons from ions in hot accretion flows \citep[e.g.,][]{Manmoto1997ApJ...489..791M,Kafexhiu2019}.

\subsection{Fitting Results}
\label{sec:fitting_results}

Following \citet{Inoue2018}, the total model comprises the corona, a jet, and unresolved star formation in the host galaxy. The jet is modeled as a single power law, $F_{\rm jet}(\nu)=A_{\rm jet}(\nu/\nu_0)^{-\alpha_{\rm jet}}$ with $\nu_0=100$~GHz. The star-formation contribution consists of thermal free-free and galactic synchrotron components with spectral indices fixed at 0.1 and 0.8 \citep{Magnelli2015} and normalizations $A_{\rm SF,ff}$ and $A_{\rm SF,syn}$, respectively. Because this extended emission is only partially captured by each observation, both components are multiplied by the beam-dilution factor $\min(1,\theta_{\rm maj}\theta_{\rm min}/\theta_{\rm SF}^2)$, where $\theta_{\rm maj}$ and $\theta_{\rm min}$ are the synthesized-beam axes of each measurement and $\theta_{\rm SF}$ is the fitted angular size of the star-forming region. The correction matters only for the lower-resolution VLA and ATCA data. For the corona, we parameterize $w_B$ and $w_n$ by a single parameter $s$ following the self-similar solution of hot accretion flows with outflow \citep{Yuan2014},
\begin{equation}
    w_B=\frac{5}{4}-\frac{s}{2},\qquad w_n=\frac{3}{2}-s,\label{eq:selfsimilar}
\end{equation}
where $s=0$ corresponds to a flow without mass loss and $s>0$ to a flow whose accretion rate decreases inward as $\dot M\propto r^{s}$. The corona is then described by four free parameters, $p$, $s$, $B_0$, and $r_{\rm out}$, and the full model by $N_{\rm dim}=9$ parameters including $A_{\rm jet}$, $\alpha_{\rm jet}$, $\theta_{\rm SF}$, $A_{\rm SF,ff}$, and $A_{\rm SF,syn}$. For comparison, we also fit a uniform spherical corona ($w_B=w_n=w_T=0$).

We fit the model with a Gaussian likelihood,
\begin{equation}
    \ln\mathcal{L}(\boldsymbol{\theta})=-\frac{1}{2}\sum_{i=1}^{N}\left[\frac{\left(F_{\nu,i}^{\rm obs}-F_{\nu,i}^{\rm mod}(\boldsymbol{\theta})\right)^2}{\sigma_i^2}+\ln\left(2\pi\sigma_i^2\right)\right],\label{eq:likelihood}
\end{equation}
where $F_{\nu,i}^{\rm obs}$ and $\sigma_i$ are the observed flux density and its uncertainty at frequency $\nu_i$ and $F_{\nu,i}^{\rm mod}(\boldsymbol{\theta})$ is the model. The uncertainties are those of \citet{Inoue2018}, which include the absolute flux-calibration uncertainty in quadrature with the statistical error: 3 to 10\% for the VLA and ATCA data, and 5\% (Bands 3 and 4) and 10\% (Band 6) for the ALMA data. All priors are uniform over the ranges listed in Appendix~\ref{app:priors}. We sample the posterior with the affine-invariant ensemble sampler \texttt{emcee} \citep{ForemanMackey2013}, running each geometry independently with 40 walkers for $4.7\times10^4$ to $1.3\times10^5$ steps. The acceptance fractions, integrated autocorrelation times, burn-in, thinning, and convergence diagnostics are summarized in Appendix~\ref{app:mcmc_diagnostics}. We quote the posterior median and the 16th and 84th percentiles throughout.

\begin{figure}[t]
\centering
\includegraphics[width=\columnwidth]{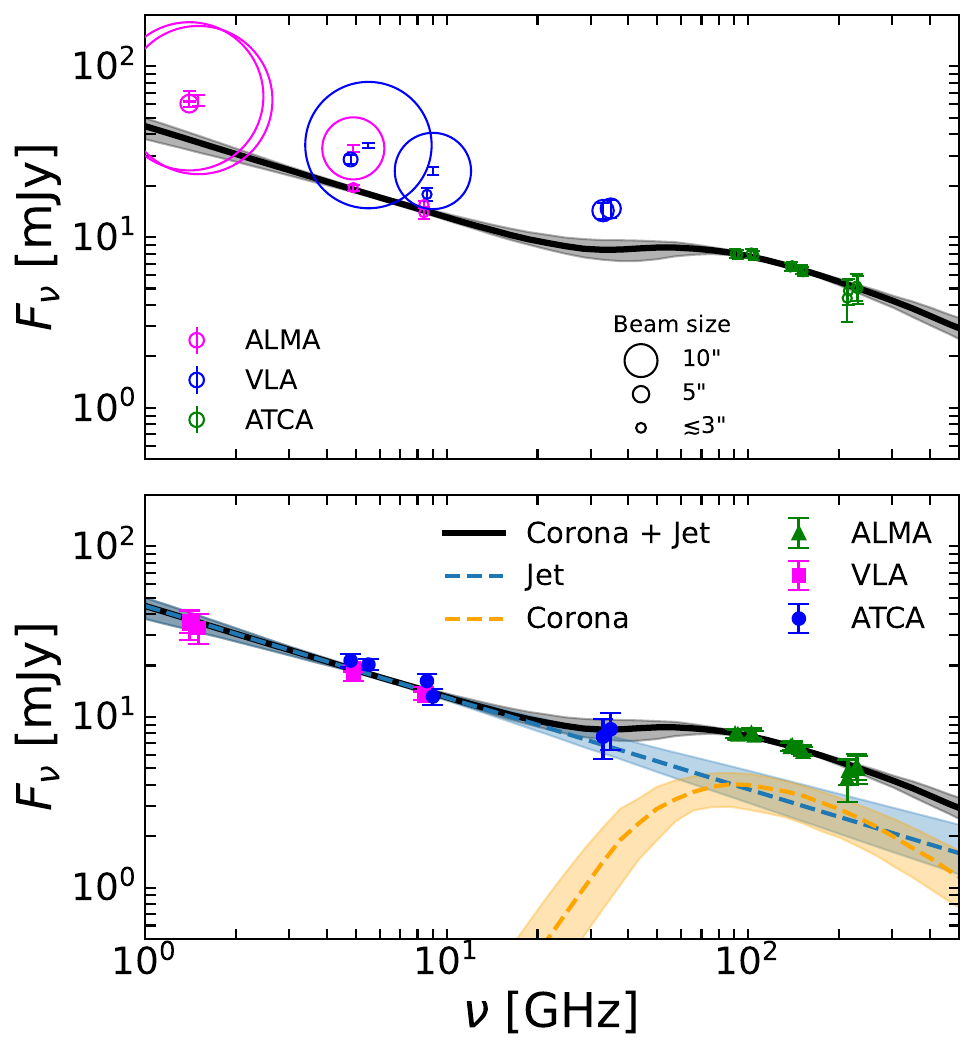}
\caption{Radio-to-mm spectral energy distribution of IC~4329A with the best-fit cylindrical model. Top: observed flux densities from VLA (magenta), ATCA (blue), and ALMA (green); the marker size indicates the synthesized beam size as shown in the legend (beams smaller than $3''$ are drawn at the minimum size). The gray line is the total model (corona and jet), with the band showing the $1\sigma$ uncertainty. Bottom: the same data with the star-formation component subtracted, together with the corona (orange dashed) and jet (blue dashed) components; bands show their $1\sigma$ uncertainties.}
\label{fig:spectrum_slab}
\end{figure}

Figure~\ref{fig:spectrum_slab} shows the cylindrical fit together with the data, and Table~\ref{tab:results} lists the parameters for the three geometries and the uniform model. The jet dominates below $\sim 10$~GHz, and the coronal component, which peaks at the SSA turnover, dominates at $\sim 50$--100~GHz and flattens the total spectrum as required by the ALMA data. All three geometries reproduce the data with comparable quality (reduced $\chi^2=0.75$ to $0.77$ for 16 degrees of freedom), and the jet and star-formation parameters are nearly identical among them. The coronal parameters are also consistent within $2\sigma$: $p=3.6$, $B_0=55$ to 67~G, and $s=0.70$ to 1.15, corresponding to $w_B=0.67$ to 0.90, and $r_{\rm out}=215$ to $258\,R_g$. The uniform model fits the data equally well ($\chi^2$ = 11.9 for 17 degrees of freedom, against 12.2 for 16), so the spectrum alone cannot discriminate between the two; we adopt the radial structure because it connects the mm-emitting region to the compact X-ray corona and produces the observed spread of mm slopes at a single $p$ (Sections~\ref{sec:introduction} and~\ref{sec:analytic_representation}).

\begin{figure}[t]
\centering
\includegraphics[width=\columnwidth]{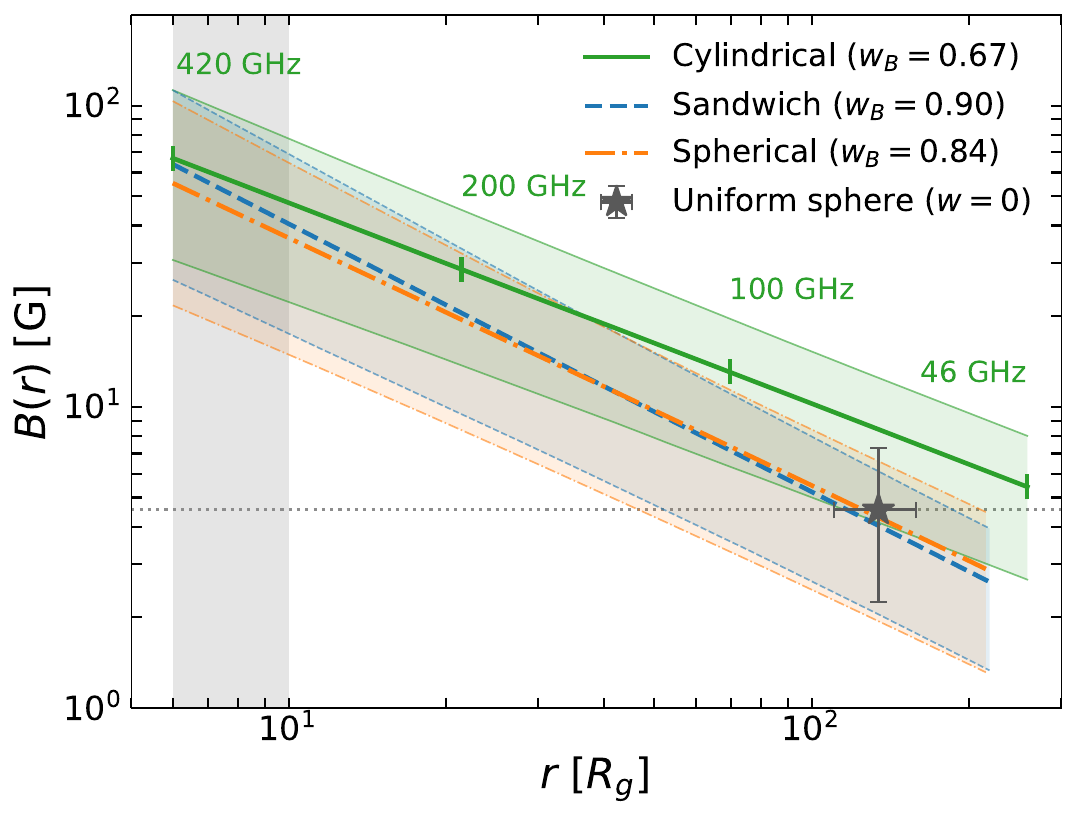}
\caption{Radial profiles of the coronal magnetic field of IC~4329A for the three geometries, $B(r)=B_0(r/r_{\rm in})^{-w_B}$ with $w_B=5/4-s/2$ (Table~\ref{tab:results}). Lines show the posterior median of $B(r)$ and span the radial extent of each corona; shaded bands show the 16th--84th percentile range for each geometry. Ticks on the cylindrical profile mark where the local SSA turnover frequency $\nu_{\rm ssa}(r)$, evaluated at the posterior medians, takes the labeled values. The star with the dotted line shows the field strength and outer radius of the uniform spherical model, with error bars showing the 16th--84th percentiles. The gray region marks $r\lesssim10\,R_g$, where the X-ray corona is thought to reside \citep{Ricci2018MNRAS.480.1819R,Kamraj2022,Laha2025}.}
\label{fig:bprofile}
\end{figure}

Figure~\ref{fig:bprofile} shows the resulting magnetic-field profiles. For the cylindrical geometry, the field decreases from $B_0=66.9^{+45.7}_{-36.2}$~G at $r_{\rm in}=6R_g$ to $B(r_{\rm out})=5.30^{+2.48}_{-2.51}$~G at $r_{\rm out}=258^{+76}_{-64}\,R_g$, that is, by an order of magnitude across the corona. The sandwich and spherical profiles agree with it within about $1\sigma$. We compare these profiles with the uniform model in Section~\ref{sec:mm_measures}.

\begin{deluxetable}{lcccc}
\tablecaption{Best-fit parameters of the corona models for IC~4329A.\label{tab:results}}
\tablewidth{0pt}
\tablehead{\colhead{Parameter} & \colhead{Cylindrical} & \colhead{Sandwich} & \colhead{Spherical} & \colhead{Uniform spherical ($w=0$)}}
\startdata
$p$                      & $3.58^{+0.29}_{-0.48}$ & $3.58^{+0.29}_{-0.43}$ & $3.60^{+0.28}_{-0.49}$ & $3.49^{+0.36}_{-0.52}$ \\
$s$                      & $1.15^{+0.19}_{-0.15}$ & $0.70^{+0.26}_{-0.19}$ & $0.81^{+0.36}_{-0.25}$ & \nodata \\
$B_0$ [G]                & $66.9^{+45.7}_{-36.2}$ & $63.9^{+48.6}_{-37.5}$ & $55.3^{+48.2}_{-33.6}$ & $4.55^{+2.76}_{-2.30}$ \\
$r_{\rm out}$ [$R_g$]    & $258.2^{+76.0}_{-63.7}$ & $218.6^{+77.7}_{-60.0}$ & $215.1^{+78.7}_{-56.6}$ & $134.1^{+23.8}_{-24.0}$ \\
$B(r_{\rm out})$ [G]$^{\dagger}$ & $5.30^{+2.48}_{-2.51}$ & $2.51^{+1.37}_{-1.16}$ & $2.70^{+1.69}_{-1.39}$ & $4.55^{+2.76}_{-2.30}$ \\
\hline
$A_{\rm jet}$ [mJy]      & $3.71^{+1.03}_{-0.79}$ & $3.73^{+1.08}_{-0.81}$ & $3.79^{+1.05}_{-0.82}$ & $3.91^{+1.16}_{-0.91}$ \\
$\alpha_{\rm jet}$       & $0.542^{+0.088}_{-0.089}$ & $0.541^{+0.089}_{-0.093}$ & $0.535^{+0.090}_{-0.089}$ & $0.522^{+0.096}_{-0.094}$ \\
$\theta_{\rm SF}$ [arcsec] & $6.30^{+0.50}_{-0.39}$ & $6.30^{+0.52}_{-0.39}$ & $6.31^{+0.51}_{-0.39}$ & $6.15^{+0.41}_{-0.34}$ \\
$A_{\rm SF,ff}$ [mJy]    & $4.71^{+2.06}_{-1.96}$ & $4.66^{+2.15}_{-2.00}$ & $4.49^{+2.09}_{-1.96}$ & $4.88^{+2.08}_{-2.04}$ \\
$A_{\rm SF,syn}$ [mJy]   & $0.787^{+0.279}_{-0.293}$ & $0.796^{+0.280}_{-0.304}$ & $0.816^{+0.277}_{-0.299}$ & $0.793^{+0.288}_{-0.305}$ \\
\hline
Reduced $\chi^2$ (dof)   & 0.76 (16) & 0.75 (16) & 0.77 (16) & 0.70 (17) \\
\enddata
\tablecomments{Posterior medians with 16th and 84th percentiles. Fixed parameters: $\tau_{\rm T}=2.34$ and $kT_{e,0}=50$~keV for the spherical geometry and $\tau_{\rm T}=0.68$ and $kT_{e,0}=61$~keV for the slab-like geometries \citep{Brenneman2014}; $\eta=0.04$; $H_{\rm cyl}=0.1\,r_{\rm out}$; $h_{\rm san}=0.2$; $w_T=0$ (Section~\ref{sec:ic4329a_setup}). The radial indices follow Equation~(\ref{eq:selfsimilar}), except for the uniform spherical model, for which $w_B=w_n=w_T=0$. $^{\dagger}$Derived from the posterior samples of $B_0$, $r_{\rm out}$, and $s$; equal to $B_0$ for the uniform model.}
\end{deluxetable}

\subsection{Comparison between the Full and SSA-superposition Models}\label{sec:comparison}

To compare the two models on an equal footing, we replace the outflow parameterization of Equation~(\ref{eq:selfsimilar}) by the common index of Equation~(\ref{eq:w_condition}), $w_B=w_n\equiv w$ with $w_T=0$, which the SSA-superposition model assumes, and fix $p=3$ in both. The full model then has $N_{\rm dim}=8$ free parameters ($w$, $B_0$, $r_{\rm out}$, and the five jet and star-formation parameters) and the SSA-superposition model likewise eight ($w$, $f_{\rm out}$, $\nu_{\rm out}$, and the same five), from which $B_0$, $r_{\rm out}$, and $B(r_{\rm out})$ are derived through Section~\ref{sec:analytic_physical_parameters}. Both fits use the same uniform prior on $w$ and on the shared parameters (Appendix~\ref{app:priors}). The sampling configurations and diagnostics are again summarized in Appendix~\ref{app:mcmc_diagnostics}.

\begin{figure}[t]
\centering
\includegraphics[width=\columnwidth]{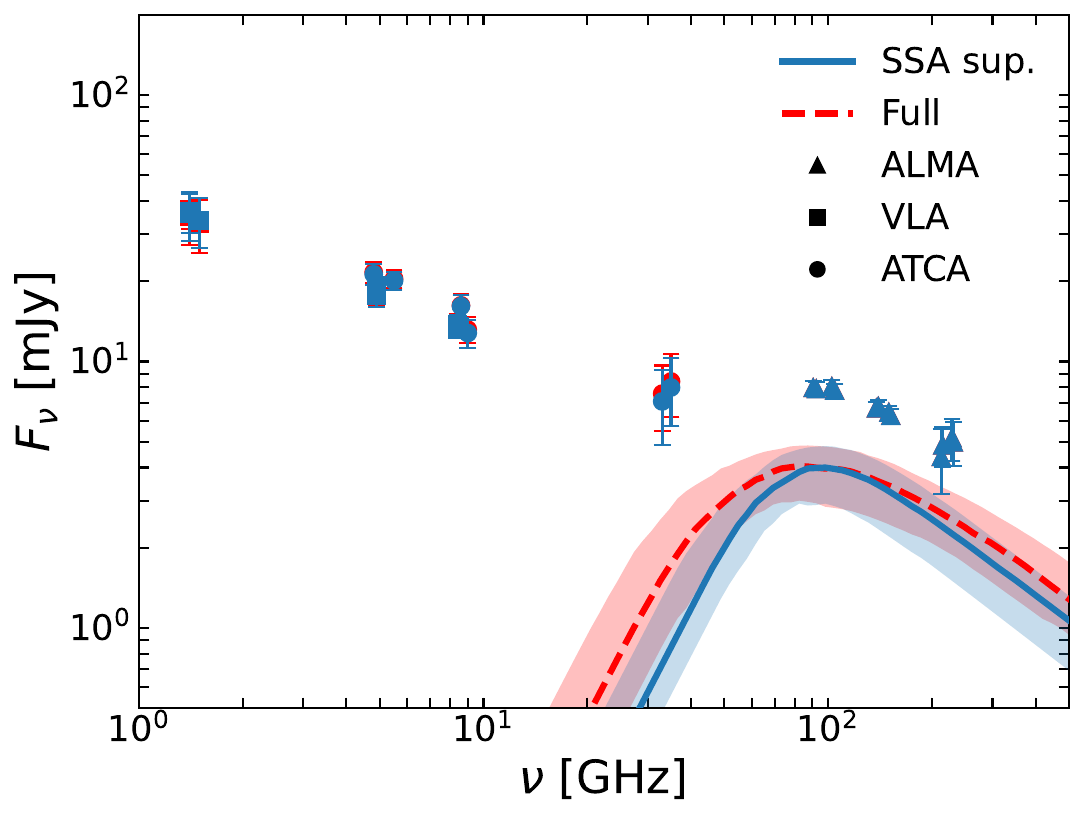}
\caption{Coronal component of IC~4329A from the full (red dashed) and SSA-superposition (blue solid) fits with the common radial index $w$ and $p=3$ (Table~\ref{tab:analytic}). The data are shown after subtracting the star-formation component; marker shapes indicate the instruments. Bands show the 1$\sigma$ uncertainties.}
\label{fig:spectrum_comp_ana}
\end{figure}

Figure~\ref{fig:spectrum_comp_ana} and Table~\ref{tab:analytic} compare the results. The two fits reproduce the data equally well (reduced $\chi^2=0.70$ for 17 degrees of freedom), their coronal spectra agree within the uncertainties over the observed band, and the jet and star-formation parameters agree well within $1\sigma$. The coronal structural parameters differ more: the full-model fit gives $w=0.53^{+0.15}_{-0.22}$, whereas the SSA-superposition model fit gives $w=0.12^{+0.19}_{-0.07}$, with correspondingly different $B_0$ and $r_{\rm out}$, although the field at the outer edge, which the data constrain most directly, agrees (3.8 versus 4.4~G). We examine the origin of this difference in Section~\ref{sec:systematics}.

\begin{deluxetable}{lcc}
\tablecaption{Best-fit parameters of the full and SSA-superposition models with the common radial index.\label{tab:analytic}}
\tablewidth{0pt}
\tablehead{\colhead{Parameter} & \colhead{Full} & \colhead{SSA-superposition}}
\startdata
$w$                          & $0.531^{+0.154}_{-0.218}$ & $0.116^{+0.190}_{-0.066}$ \\
$B_0$ [G]                    & $25.4^{+20.5}_{-13.7}$ & $6.55^{+5.68}_{-1.72}$$^{\dagger}$ \\
$r_{\rm out}$ [$R_g$]        & $225.6^{+88.3}_{-63.3}$ & $147.5^{+36.8}_{-24.6}$$^{\dagger}$ \\
$B(r_{\rm out})$ [G]$^{\dagger}$ & $3.75^{+0.95}_{-0.96}$ & $4.44^{+0.66}_{-0.91}$ \\
$\nu_{\rm ssa}(r_{\rm in})$ [GHz]$^{\dagger}$ & $301^{+158}_{-128}$ & $114^{+64}_{-22}$ \\
\hline
$f_{\rm out}$ [mJy]          & --- & $60.9^{+83.1}_{-41.6}$ \\
$\nu_{\rm out}$ [GHz]        & --- & $75.6^{+11.1}_{-17.6}$ \\
\hline
$A_{\rm jet}$ [mJy]          & $3.73^{+1.04}_{-0.80}$ & $3.70^{+1.07}_{-0.80}$ \\
$\alpha_{\rm jet}$           & $0.541^{+0.088}_{-0.089}$ & $0.542^{+0.088}_{-0.092}$ \\
$\theta_{\rm SF}$ [arcsec]   & $6.32^{+0.52}_{-0.40}$ & $6.21^{+0.44}_{-0.36}$ \\
$A_{\rm SF,ff}$ [mJy]        & $4.60^{+2.10}_{-1.97}$ & $5.15^{+2.02}_{-1.99}$ \\
$A_{\rm SF,syn}$ [mJy]       & $0.799^{+0.278}_{-0.296}$ & $0.747^{+0.281}_{-0.291}$ \\
\hline
Reduced $\chi^2$ (dof $=17$) & 0.696 & 0.692 \\
\enddata
\tablecomments{Both fits adopt $w_B=w_n\equiv w$, $w_T=0$, and $p=3$, with the same uniform prior on $w$. $^{\dagger}$Derived quantities computed from the posterior samples. For the SSA-superposition model, $B_0$ and $r_{\rm out}$ follow from $(w,f_{\rm out},\nu_{\rm out})$ through Equations~(\ref{eq:rout_analytic}) to (\ref{eq:B0_analytic}), and $\nu_{\rm ssa}(r_{\rm in})=\nu_{\rm out}(r_{\rm out}/r_{\rm in})^{w}$. For the full model, $\nu_{\rm ssa}(r_{\rm in})$ is computed from $B_0$ with the fixed $\tau_{\rm T}$ and $T_{e,0}$.
}
\end{deluxetable}

\section{Discussion}
\label{sec:discussion}

\subsection{What the Millimeter Spectrum Measures}\label{sec:mm_measures}
In a uniform one-zone corona, the mm slope above the turnover is set by the non-thermal electron index $p$ alone, and the observed spread of mm slopes among RQAGNs \citep{Kawamuro2022,Jana2025,VenselaarPrep} would require $p$ to range from $\sim1$ to 3. In the radially structured corona, the spectrum between the local SSA frequencies of the outer and inner edges is a superposition of local SSA spectra, and its slope can be set by the radial profiles through the index $q$ (Equation~\ref{eq:q_general}, see Figure~\ref{fig:slab_r}); $p$ sets the slope above $\nu_{\rm ssa}(r_{\rm in})$, and also below it when the radial profiles are shallow (Section~\ref{sec:analytic_representation}). For IC~4329A, the fitted profiles lie near or below this threshold, so the ALMA band samples mainly the optically thin emission of the outermost annuli. The diversity of the mm slopes of RQAGNs may nevertheless reflect a diversity of radial structures at a similar $p$, which sources with flatter mm spectra would test.

The spectrum also constrains the radial profile of the magnetic field, which a uniform model cannot. For the cylindrical geometry, the field decreases by an order of magnitude across the corona, from $\simeq67$~G at $r_{\rm in}$ to $\simeq5.3$~G at $r_{\rm out}$ (Table~\ref{tab:results}). The uniform model fitted to the same data ($w_B=w_n=w_T=0$) gives $B=4.55^{+2.76}_{-2.30}$~G and a radius of $134\pm24\,R_g$. This fit is not wrong, but it returns a single point in the outer half of the profile: the sandwich and spherical profiles pass through 4.55~G at $r=117^{+69}_{-65}$ and $125^{+86}_{-79}\,R_g$, close to the fitted uniform radius, and the cylindrical profile approaches this value at the outer edge (Figure~\ref{fig:bprofile}). A one-zone fit does not see the stronger field inside. The same holds for the independent one-zone estimates for IC~4329A. Day-scale mm variability implies a size of 0.9 to 1.3~light-days \citep{Shablovinskaya2024}, and the radio-to-far-infrared spectral energy distribution gives $\simeq1$~light-day \citep{delPalacio2025A&A...701A..41D}. These correspond to 130--190 and $\simeq 150\,R_g$ for our $M_{\rm BH}$, in agreement with our uniform fit. Our uniform values differ from those of \citet{Inoue2018}, 9.42~G and $78\,R_g$, because we have corrected the normalization of the non-thermal electrons and the absorption coefficient.

\subsection{Where the Millimeter Emission Originates}
\label{sec:mm_origin}

The central result of this paper is that the mm emission of IC~4329A arises from a region that is an order of magnitude larger than the X-ray corona. Microlensing studies indicate that the X-ray corona is compact, with a size of $\lesssim20$--$30\,R_g$ \citep[e.g.,][]{Dai2010,Chartas2016,Guerras2017}, whereas our fits place the outer edge of the mm-emitting region at $r_{\rm out}\simeq260\,R_g$. Within this region, the emission at frequency $\nu$ is dominated by the annuli whose local SSA frequency is comparable to $\nu$. For the median cylindrical profile, $\nu_{\rm ssa}(r)$ decreases from $\simeq420$~GHz at $r_{\rm in}$ to $\simeq100$~GHz at $70\,R_g$ and $\simeq46$~GHz at $r_{\rm out}$ (ticks in Figure~\ref{fig:bprofile}), so the emission at $\lesssim100$~GHz comes from $\gtrsim70\,R_g$. The light-crossing time of $70\,R_g$ is $\sim11$~hr, compatible with the day-scale variability observed at 100~GHz \citep{Shablovinskaya2024}.

The X-rays, in contrast, come from the inner part of the same structure. The vertical optical depth of the cylindrical corona decreases from 0.68 at $r_{\rm in}$ to $\simeq0.18$ at $r_{\rm out}$, and since $T_e$ is constant, the Compton parameter $y\simeq4\theta_e\tau_{\rm T}$ decreases with it. If each annulus Comptonizes the photons of the underlying standard disk with a luminosity proportional to $y$, $\sim60\%$ of the Comptonized luminosity arises within $20\,R_g$ and $\sim90\%$ within $70\,R_g$, consistent with the microlensing sizes. The two bands thus sample different radii of a single, radially stratified corona.

This picture differs from that of \citet{Hankla2026ApJ...997..224H}, in which the compact corona is self-absorbed at 100~GHz and the mm emission arises from a conical outflow magnetically connected to it, mainly in the geometry of the emitting region: both require a mm photosphere far larger than the X-ray corona. \citet{Gutierrez2021A&A...649A..87G} also found a mm origin at larger radii than in the one-zone model by applying an inhomogeneous hot accretion flow model to IC~4329A. A disk-aligned structure and an outflow can be discriminated by X-ray polarimetry and multi-frequency mm monitoring (Section~\ref{sec:limitations}).

The correlation between the mm and X-ray luminosities of RQAGNs \citep{Behar2018,Kawamuro2022,Ricci2023,Venselaar2026} has been read as evidence that the two bands come from the same compact region. In our model, $n_{\rm th,0}$ and $B_0$ set the normalization of the entire radio-to-mm spectrum through the radial profiles, while $n_{\rm th,0}$ and $T_{e,0}$ set the X-ray output. The two luminosities can then correlate through the shared conditions at the inner edge even when they arise from different radii.

\subsection{Magnetization and Heating of the Corona}
\label{sec:heating}

The fitted profile gives the plasma beta of the corona. Because the corona is a two-temperature plasma in which the ions are much hotter than the electrons, the gas pressure is dominated by the ions, and we define
\begin{equation}
    \beta_p(r)\equiv\frac{8\pi\left[n_i(r)k_BT_i(r)+n_{\rm th}(r)k_BT_e(r)\right]}{B(r)^2},\label{eq:beta}
\end{equation}
with $n_i=n_{\rm th}$ and the ions at the virial temperature of a hot accretion flow, $k_BT_i\simeq GM_{\rm BH}m_p/(6r)$ \citep{Yuan2014}, that is, $\sim26$~MeV at $r_{\rm in}$. With $T_i\propto r^{-1}$, the ion term scales as $r^{2w_B-w_n-1}$, an exponent that vanishes identically for the self-similar indices of Equation~(\ref{eq:selfsimilar}) for any $s$. A radius-independent $\beta_p$ is thus built into the self-similar solution, and the fit determines its value. For the cylindrical geometry, with $n_{\rm th,0}=2.23^{+0.73}_{-0.51}\times10^{9}\,{\rm cm^{-3}}$, we obtain $\beta_p\simeq5\times10^{2}$, with a 16th--84th percentile range of $2\times10^{2}$ to $3\times10^{3}$; the electron term raises it by only $\sim10\%$ at $r_{\rm out}$. The value depends on $H_{\rm cyl}$ through $n_{\rm th,0}$ and on the ion temperature, but the conclusion does not: even the electron term alone is of order unity at $r_{\rm in}$ and larger outside ($1.22^{+5.73}_{-0.85}$ at $r_{\rm in}$ and $53^{+197}_{-34}$ at $r_{\rm out}$). The corona of IC~4329A is gas-pressure dominated throughout.

This is in line with the expectation that RQAGNs, which lack a dynamically important large-scale poloidal flux, host coronae with $\beta_p\gtrsim10$ \citep{Inoue2024PASJ...76..996I}. Since the coronal cosmic-ray power that the accretion flow can supply scales as $\beta_p^{-1}$ \citep{Inoue2024PASJ...76..996I}, it is bounded at $\sim10^{41}$~erg~s$^{-1}$ for IC~4329A, and a radially resolved $\beta_p$ of the neutrino-emitting Seyfert galaxies would sharpen the bounds on their neutrino output.

The same numbers bear on how the corona is heated. At the inner edge, the magnetic energy density $B_0^2/8\pi\simeq180$~erg~cm$^{-3}$ is $2.2^{+8.7}_{-1.8}\times10^{2}$ times that of the uniform model but only $\sim10^{-3}$ of the ion thermal energy density, and the rate at which the disk rotation can generate magnetic energy in the corona, $\sim\Omega_KB^2r^3/12\pi$ \citep{Inoue2024PASJ...76..996I}, is $\sim10^{40}$~erg~s$^{-1}$, four orders of magnitude below $L_{2-10}\sim10^{44}$~erg~s$^{-1}$ \citep{Brenneman2014,Markowitz2009,Mehdipour2018}. The field inferred from the mm band cannot power the corona even when extrapolated to $r_{\rm in}$, which sharpens the conclusion drawn earlier from one-zone fields \citep{Inoue2018}. The energy is instead held by the ions. Coulomb heating of the electrons by the virial ions, balanced by Compton cooling, gives $k_BT_e\simeq84\,\tau_{\rm T}^{2/5}(\epsilon/0.1)^{-2/5}$~keV \citep{Inoue2019,Inoue2024PASJ...76..996I}, where $\epsilon$ is the radiative efficiency, or $\simeq70$~keV for $\tau_{\rm T}=0.68$, close to the measured 61~keV. In this picture the magnetic field is not the energy reservoir but the agent that accelerates the non-thermal electrons and radiates the mm photons, and its radial profile is what the mm spectrum measures.

Localized fields can still be far stronger than the mean. Reconnection flares with locally amplified fields are expected in the inner regions of hot accretion flows even when $\beta_p\gg1$ on average \citep{Takasao2019ApJ...878L..10T,Ripperda2022ApJ...924L..32R,Inoue2024PASJ...76..996I}, and the $\sim500$~G inferred for the NGC~3783 flare, if its reconnection interpretation holds \citep{Vardi2026}, exceeds the mean field found here by an order of magnitude. Such events would contribute to the variability rather than to the time-averaged heating.

\subsection{Systematic Uncertainties and the Role of the SSA-superposition Model}\label{sec:systematics}

The coronal geometry is a systematic uncertainty of the model, but it has little effect on the results for IC~4329A. The geometry changes the model spectrum (Figure~\ref{fig:geo}) and hence the fitted parameters. All three geometries, however, reproduce the data with comparable quality (Table~\ref{tab:results}): $B_0$ spans 55 to 67~G and $r_{\rm out}$ 215 to $258\,R_g$, well within the statistical uncertainties. The largest difference is in $s$, which ranges from 0.70 to 1.15, a $1.5\sigma$ separation, so that $B(r_{\rm out})$ ranges from 2.5 to 5.3~G. The mm data alone therefore cannot constrain the geometry. Independent constraints from X-ray polarimetry or reverberation mapping would reduce the uncertainties in both $s$ and the field profile. The cylindrical value, $s=1.15^{+0.19}_{-0.15}$, exceeds the bound $s\le1$ of the outflow model from which the parameterization is taken \citep{BlandfordBegelman1999}. We use $s$ only to set the radial indices through Equation~(\ref{eq:selfsimilar}), and do not interpret its value physically. For $s=1.15$, the indices are $w_B=0.67$ and $w_n=0.35$, so the field and the density both decrease outward.

Within a given geometry, the coronal parameters are correlated (Figure~\ref{fig:corner_slab}). The strongest correlation is between $p$ and $B_0$, so that the field normalization depends on the electron index. The fitted $p=3.6^{+0.3}_{-0.5}$ is pushed toward the upper bound of its prior ($p<4$) but is consistent with $p=2.9\pm0.9$ from a hybrid coronal model of this source \citep{Inoue2019}. The radial index, $B_0$, and $r_{\rm out}$ are also positively correlated, a steeper profile accompanying a stronger inner field and a larger size (Figure~\ref{fig:corner_comp}). In contrast, $B(r_{\rm out})$ is nearly uncorrelated with the radial index and is the quantity the data constrain most directly. The jet and star-formation parameters are strongly correlated among themselves but only weakly with the coronal parameters, and hardly affect the inferred profile.

The full and SSA-superposition models agree within $1.3\sigma$ in all coronal parameters (Table~\ref{tab:analytic}), and $B(r_{\rm out})$ agrees within $0.5\sigma$ (3.8 versus 4.4~G). The largest offset is in the radial index, $w=0.53^{+0.15}_{-0.22}$ and $0.12^{+0.19}_{-0.07}$. This offset most likely arises because the data constrain $w$ only weakly. The radial index is set by the spectral slope above $\nu_{\rm out}$ (Section~\ref{sec:accuracy}), and the data extend only to 231~GHz, a factor of $\sim3$ above $\nu_{\rm out}=76$~GHz. This lies between Cases 1 and 2 of the recovery test (Table~\ref{tab:mock_recovery}), and as in Case 2, the SSA-superposition model gives lower $w$ and $B_0$. With $w$ weakly constrained, the few-percent differences between the two model spectra (Figure~\ref{fig:comp_2model}) are enough to shift $w$, and with it $B_0$ and $r_{\rm out}$ along their correlation, while $B(r_{\rm out})$ remains nearly unchanged.

The advantage of the SSA-superposition model is its cost: a single evaluation is $\sim 10^3$ times faster than the full model (Appendix~\ref{app:mcmc_diagnostics}). Together with the closed-form mapping of Section~\ref{sec:analytic_physical_parameters}, this makes it practical to fit the growing sample of RQAGNs with mm detections \citep{Kawamuro2022,Ricci2023,Jana2025,VenselaarPrep} and to measure the distribution of radial field profiles across the population, which we will pursue in future work.

\subsection{Limitations and Future Prospects}\label{sec:limitations}

Several assumptions limit the present analysis. The optical depth and electron temperature at $r_{\rm in}$ are taken from X-ray fits that assume a uniform corona \citep{Brenneman2014}; a joint fit in which the radially structured corona Comptonizes the disk photons would make the X-ray and mm descriptions self-consistent and test the outer contribution to the X-rays estimated in Section~\ref{sec:mm_origin}. The non-thermal energy fraction $\eta=0.04$ is fixed and degenerate with $B_0$ and $r_{\rm out}$ \citep{Inoue2014}, and $p$ is fixed in the SSA-superposition model, so the absolute field strength is more uncertain than the statistical errors suggest. The thermal emission from cold dust in the host galaxy, which rises above $\sim300$~GHz \citep{Inoue2019}, is not included. Because it overlaps the turnover of the inner edge ($\nu_{\rm ssa}(r_{\rm in})\simeq300\text{--}400$~GHz), data at these frequencies cannot constrain the inner edge until it is separated from the coronal emission. The slab treatment is adequate for $\phi\lesssim40^\circ$ but not for edge-on views, and the plasma beta of Section~\ref{sec:heating} is a vertical average over the slab. In a stratified corona the gas pressure falls with height faster than the magnetic pressure, so that the upper layers, where the non-thermal electrons may reside, can approach equipartition \citep{Jiang2014}. The radio and X-ray data are not simultaneous \citep{Oh2018,Kawamuro2018}. Finally, we adopt $M_{\rm BH}=1.2\times10^{8}\,M_\odot$ to match \citet{Inoue2018}; the reverberation-mapping mass of $6.8\times10^{7}\,M_\odot$ \citep{Bentz2023} would require refitting.

A slab-like corona misaligned with the black hole spin would precess through the Lense--Thirring effect \citep{Ingram2009}, and the mm flux would then be modulated through the viewing-angle dependence of Equation~(\ref{eq:cylindrical}). For IC~4329A, the precession period of a region extending to $\sim260\,R_g$ is of order centuries even for a maximally spinning black hole, so no modulation is expected on observable timescales. The period scales with the black hole mass, however, and an inclination modulation of the Fe~K$\alpha$ line with a period of $\approx210$~ks, interpreted as the precession of a tilted inner disk on scales of $\sim10^{2}\,R_g$, has recently been found in the low-mass AGN NGC~4395 \citep{Kawamuro2026ApJ..1005L..62K}. If the mm-emitting corona of such a source shares the tilt of the inner disk, its mm flux should be modulated at the same period, which mm monitoring of low-mass AGNs could test.

Each of these limitations is observationally tractable. Dense coverage between $\sim30$ and 300~GHz with ALMA Band~1 and the ngVLA would sample the SSA turnover and separate the field normalization from its radial gradient. Observations in ALMA Bands~7 and 8 (275--500~GHz), fitted with a cold dust component added to the model, would capture the inner-edge turnover and constrain the radial index directly. Simultaneous X-ray and mm observations with X-ray polarimetry would determine $\tau_{\rm T}$, $T_e$, the geometry, and the radial profiles together; detection of the MeV tail would constrain $\eta$ and $p$ \citep{Inoue2008,Inoue2019}; and mm monitoring with a cadence from minutes to days would separate coherent changes of the radial structure from localized flares.

\section{Conclusions}
\label{sec:conclusion}

We have developed a synchrotron emission model for RQAGN coronae that incorporates radial variations of the magnetic field, electron temperature, and electron density, and applied it to the radio-to-mm spectrum of IC~4329A. The mm spectrum of such a corona is a superposition of local SSA spectra, with the low-frequency turnover set by the outer edge and the high-frequency turnover by the inner edge. Between the two, the slope is set mainly by the radial profiles rather than by the electron index $p$, so that the wide range of mm slopes observed among RQAGNs can arise at a similar $p$.

For IC~4329A with the cylindrical geometry, the magnetic field decreases from $B_0=67^{+46}_{-36}$~G at $r_{\rm in}=6\,R_g$ to $5.3\pm2.5$~G at $r_{\rm out}=258^{+76}_{-64}\,R_g$. The sandwich and spherical geometries fit the data equally well and give consistent profiles. A uniform model fitted to the same data gives $4.6^{+2.8}_{-2.3}$~G and $134\pm24\,R_g$, a single point in the outer half of these profiles. The field at the outer edge is the quantity the data constrain most directly, whereas $B_0$ is degenerate with the radial index, $p$, and the fixed non-thermal energy fraction.

The mm-emitting region is thus an order of magnitude larger than the X-ray corona. Because the optical depth and the Compton-y parameter decrease outward, the X-rays come from the inner part of the same structure, whereas the emission at $\lesssim100$~GHz comes from $\gtrsim70\,R_g$. The correlation between the mm and X-ray luminosities can then reflect the shared conditions at the inner edge rather than a common emitting volume.

The corona is gas-pressure dominated throughout. With the ions at the virial temperature, $\beta_p\simeq5\times10^{2}$, and even the electron pressure alone is comparable to the magnetic pressure at $r_{\rm in}$ and larger outside. The rate at which the disk rotation can supply magnetic energy, $\sim10^{40}$~erg~s$^{-1}$, is four orders of magnitude below the X-ray luminosity, so the magnetic field is not the energy reservoir that heats the corona.

We have also constructed an SSA-superposition model, which replaces the radial integration with an integral over the local SSA frequencies and maps its parameters onto $w$, $r_{\rm out}$, and $B_0$ in closed form. It reproduces the full-model spectra to within 3.5\% at a cost per evaluation $\sim10^{3}$ times lower. For IC~4329A, the two models agree within $0.5\sigma$ in $B(r_{\rm out})$ and within $1.3\sigma$ in the other coronal parameters. The radial index is the least constrained, because the data extend only a factor of $\sim3$ above the SSA frequency of the outer edge. Observations at 275 to 500~GHz, fitted together with the cold dust emission, would reach the turnover of the inner edge and constrain it directly, and the SSA-superposition model makes such fits practical for the growing sample of RQAGNs with mm detections.

\begin{acknowledgements}
We thank Sophie Venselaar for helpful comments on the manuscript, and Sierra Elbert for compiling millimeter spectral index data from publicly available archives during her research visit to Osaka University, which motivated this study.

Y.I. is supported by JST FOREST Program (Grant Number JPMJFR256L, Japan),
MEXT SPReAD Program (Grant Number JPMXP1726291302, Japan), and
JSPS KAKENHI grant Nos. JP22K18277, JP26H00604, and JP26K22331. 

A.D. is supported by JSPS KAKENHI Grant Number JP20K04020.

This paper makes use of the following ALMA data: ADS/JAO.ALMA\#2016.1.01140.S. ALMA is a partnership of ESO (representing its member states), NSF (USA) and NINS (Japan), together with NRC (Canada), NSTC and ASIAA (Taiwan), and KASI (Republic of Korea), in cooperation with the Republic of Chile. The Joint ALMA Observatory is operated by ESO, AUI/NRAO and NAOJ. This paper also makes use of archival VLA data. The National Radio Astronomy Observatory and Green Bank Observatory are facilities of the U.S. National Science Foundation operated under cooperative agreement by Associated Universities, Inc. This paper makes use of archival data obtained through the Australia Telescope Online Archive (\url{https://atoa.atnf.csiro.au}). The Australia Telescope Compact Array is part of the Australia Telescope National Facility (\url{https://ror.org/05qajvd42}), which is funded by the Australian Government for operation as a National Facility managed by CSIRO. We acknowledge the Gomeroi people as the Traditional Owners of the Observatory site.

\end{acknowledgements}

\facilities{ALMA, VLA, ATCA}

\software{emcee \citep{ForemanMackey2013}, NumPy \citep{Harris2020}, SciPy \citep{Virtanen2020}, Matplotlib \citep{Hunter2007}}

\bibliography{sample701}

@ARTICLE{Gutierrez2021A&A...649A..87G,
       author = {{Guti{\'e}rrez}, E.~M. and {Vieyro}, F.~L. and {Romero}, G.~E.},
        title = "{Nonthermal processes in hot accretion flows onto supermassive black holes: An inhomogeneous model}",
      journal = {\aap},
         year = 2021,
        month = may,
       volume = {649},
          eid = {A87},
        pages = {A87},
          doi = {10.1051/0004-6361/202039671},
archivePrefix = {arXiv},
       eprint = {2102.11921},
 primaryClass = {astro-ph.HE},
       adsurl = {https://scixplorer.org/abs/2021A&A...649A..87G}
}

@ARTICLE{Kawamuro2026ApJ..1005L..62K,
       author = {{Kawamuro}, Taiki and {Yamada}, Satoshi and {Noda}, Hirofumi and {Inoue}, Yoshiyuki and {Ogawa}, Shoji and {Mizumoto}, Misaki},
        title = "{XRISM Time-resolved Fe K{\ensuremath{\alpha}} Spectroscopy of NGC 4395: Time-variable Inner-disk Emission}",
      journal = {\apjl},
         year = 2026,
        month = jul,
       volume = {1005},
       number = {2},
          eid = {L62},
        pages = {L62},
          doi = {10.3847/2041-8213/ae796e},
archivePrefix = {arXiv},
       eprint = {2606.21180},
 primaryClass = {astro-ph.HE},
       adsurl = {https://ui.adsabs.harvard.edu/abs/2026ApJ..1005L..62K}
}

@ARTICLE{Ripperda2022ApJ...924L..32R,
       author = {{Ripperda}, B. and {Liska}, M. and {Chatterjee}, K. and {Musoke}, G. and {Philippov}, A.~A. and {Markoff}, S.~B. and {Tchekhovskoy}, A. and {Younsi}, Z.},
        title = "{Black Hole Flares: Ejection of Accreted Magnetic Flux through 3D Plasmoid-mediated Reconnection}",
      journal = {\apjl},
         year = 2022,
        month = jan,
       volume = {924},
       number = {2},
          eid = {L32},
        pages = {L32},
          doi = {10.3847/2041-8213/ac46a1},
archivePrefix = {arXiv},
       eprint = {2109.15115},
 primaryClass = {astro-ph.HE},
       adsurl = {https://ui.adsabs.harvard.edu/abs/2022ApJ...924L..32R}
}

@ARTICLE{Takasao2019ApJ...878L..10T,
       author = {{Takasao}, Shinsuke and {Tomida}, Kengo and {Iwasaki}, Kazunari and {Suzuki}, Takeru K.},
        title = "{Giant Protostellar Flares: Accretion-driven Accumulation and Reconnection-driven Ejection of Magnetic Flux in Protostars}",
      journal = {\apjl},
         year = 2019,
        month = jun,
       volume = {878},
       number = {1},
          eid = {L10},
        pages = {L10},
          doi = {10.3847/2041-8213/ab22bb},
archivePrefix = {arXiv},
       eprint = {1902.02007},
 primaryClass = {astro-ph.SR},
       adsurl = {https://ui.adsabs.harvard.edu/abs/2019ApJ...878L..10T}
}

@ARTICLE{Manmoto1997ApJ...489..791M,
       author = {{Manmoto}, T. and {Mineshige}, S. and {Kusunose}, M.},
        title = "{Spectrum of Optically Thin Advection-dominated Accretion Flow around a Black Hole: Application to Sagittarius A*}",
      journal = {\apj},
         year = 1997,
        month = nov,
       volume = {489},
       number = {2},
        pages = {791-803},
          doi = {10.1086/304817},
archivePrefix = {arXiv},
       eprint = {astro-ph/9708234},
 primaryClass = {astro-ph},
       adsurl = {https://ui.adsabs.harvard.edu/abs/1997ApJ...489..791M}
}

@ARTICLE{Ly2026ApJ..1004...27L,
       author = {{Ly}, Minh Nhat and {Inoue}, Yoshiyuki and {Sentoku}, Yasuhiko and {Sano}, Takayoshi},
        title = "{Proton Acceleration by Collisionless Shocks in Supermassive Black Hole Coronae: Implications for High-energy Neutrinos}",
      journal = {\apj},
         year = 2026,
        month = jun,
       volume = {1004},
       number = {1},
          eid = {27},
        pages = {27},
          doi = {10.3847/1538-4357/ae61ab},
archivePrefix = {arXiv},
       eprint = {2601.01999},
 primaryClass = {astro-ph.HE},
       adsurl = {https://ui.adsabs.harvard.edu/abs/2026ApJ..1004...27L}
}

@ARTICLE{Yamada2024ApJ...968..116Y,
       author = {{Yamada}, Tomoya and {Sakai}, Nobuyuki and {Inoue}, Yoshiyuki and {Michiyama}, Tomonari},
        title = "{Deciphering Radio Emissions from Accretion Disk Winds in Radio-quiet Active Galactic Nuclei}",
      journal = {\apj},
         year = 2024,
        month = jun,
       volume = {968},
       number = {2},
          eid = {116},
        pages = {116},
          doi = {10.3847/1538-4357/ad3a63},
archivePrefix = {arXiv},
       eprint = {2404.04632},
 primaryClass = {astro-ph.HE},
       adsurl = {https://ui.adsabs.harvard.edu/abs/2024ApJ...968..116Y}
}

@ARTICLE{Hankla2026ApJ...997..224H,
       author = {{Hankla}, Amelia M. and {Philippov}, Alexander and {Mbarek}, Rostom and {Mushotzky}, Richard F. and {Musoke}, G. and {Gro{\v{s}}elj}, Daniel and {Liska}, Matthew},
        title = "{An Outflow from the X-Ray Corona as the Origin of Millimeter Emission from Radio-quiet AGNs}",
      journal = {\apj},
         year = 2026,
        month = feb,
       volume = {997},
       number = {2},
          eid = {224},
        pages = {224},
          doi = {10.3847/1538-4357/ae2478},
archivePrefix = {arXiv},
       eprint = {2512.01662},
 primaryClass = {astro-ph.HE},
       adsurl = {https://ui.adsabs.harvard.edu/abs/2026ApJ...997..224H}
}

@ARTICLE{Mutie2025MNRAS.539..808M,
       author = {{Mutie}, Isaac M. and {del Palacio}, Santiago and {Beswick}, Robert J. and {Williams-Baldwin}, David and {Gallimore}, Jack F. and {Gallagher}, John S. and {Aalto}, Susanne E. and {Baki}, Paul O.},
        title = "{A consistent radio to sub-mm pc-scale study of the nucleus of NGC 1068}",
      journal = {\mnras},
         year = 2025,
        month = may,
       volume = {539},
       number = {2},
        pages = {808-819},
          doi = {10.1093/mnras/staf524},
archivePrefix = {arXiv},
       eprint = {2503.20303},
 primaryClass = {astro-ph.GA},
       adsurl = {https://ui.adsabs.harvard.edu/abs/2025MNRAS.539..808M}
}

@ARTICLE{IceCube2026ApJ..1000L..26A,
       author = {{Abbasi}, R. and {Ackermann}, M. and {Adams}, J. and {Agarwalla}, S.~K. and {Aguilar}, J.~A. and {Ahlers}, M. and {Alameddine}, J.~M. and {Ali}, S. and {Amin}, N.~M. and {Andeen}, K. and {Arg{\"u}elles}, C. and {Ashida}, Y. and {Athanasiadou}, S. and {Axani}, S.~N. and {Babu}, R. and {Bai}, X. and {Baines-Holmes}, J. and {Balagopal V.}, A. and {Barwick}, S.~W. and {Bash}, S. and {Basu}, V. and {Bay}, R. and {Beatty}, J.~J. and {Becker Tjus}, J. and {Behrens}, P. and {Beise}, J. and {Bellenghi}, C. and {Benkel}, B. and {BenZvi}, S. and {Berley}, D. and {Bernardini}, E. and {Besson}, D.~Z. and {Blaufuss}, E. and {Bloom}, L. and {Blot}, S. and {Bodo}, I. and {Bontempo}, F. and {Book Motzkin}, J.~Y. and {Boscolo Meneguolo}, C. and {B{\"o}ser}, S. and {Botner}, O. and {B{\"o}ttcher}, J. and {Braun}, J. and {Brinson}, B. and {Brisson-Tsavoussis}, Z. and {Burley}, R.~T. and {Butterfield}, D. and {Campana}, M.~A. and {Carloni}, K. and {Carpio}, J. and {Chattopadhyay}, S. and {Chau}, N. and {Chen}, Z. and {Chirkin}, D. and {Choi}, S. and {Clark}, B.~A. and {Coleman}, A. and {Coleman}, P. and {Collin}, G.~H. and {Coloma Borja}, D.~A. and {Connolly}, A. and {Conrad}, J.~M. and {Cowen}, D.~F. and {De Clercq}, C. and {DeLaunay}, J.~J. and {Delgado}, D. and {Delmeulle}, T. and {Deng}, S. and {Desiati}, P. and {de Vries}, K.~D. and {de Wasseige}, G. and {DeYoung}, T. and {D{\'\i}az-V{\'e}lez}, J.~C. and {DiKerby}, S. and {Ding}, T. and {Dittmer}, M. and {Domi}, A. and {Draper}, L. and {Dueser}, L. and {Durnford}, D. and {Dutta}, K. and {DuVernois}, M.~A. and {Ehrhardt}, T. and {Eidenschink}, L. and {Eimer}, A. and {Eller}, P. and {Ellinger}, E. and {Els{\"a}sser}, D. and {Engel}, R. and {Erpenbeck}, H. and {Esmail}, W. and {Eulig}, S. and {Evans}, J. and {Evenson}, P.~A. and {Fan}, K.~L. and {Fang}, K. and {Farrag}, K. and {Fazely}, A.~R. and {Fedynitch}, A. and {Feigl}, N. and {Finley}, C. and {Fischer}, L. and {Fox}, D. and {Franckowiak}, A. and {Fukami}, S. and {F{\"u}rst}, P. and {Gallagher}, J. and {Ganster}, E. and {Garcia}, A. and {Garcia}, M. and {Garg}, G. and {Genton}, E. and {Gerhardt}, L. and {Ghadimi}, A. and {Gl{\"u}senkamp}, T. and {Gonzalez}, J.~G. and {Goswami}, S. and {Granados}, A. and {Grant}, D. and {Gray}, S.~J. and {Griffin}, S. and {Griswold}, S. and {Groth}, K.~M. and {Guevel}, D. and {G{\"u}nther}, C. and {Gutjahr}, P. and {Ha}, C. and {Haack}, C. and {Hallgren}, A. and {Halve}, L. and {Halzen}, F. and {Hamacher}, L. and {Ha Minh}, M. and {Handt}, M. and {Hanson}, K. and {Hardin}, J. and {Harnisch}, A.~A. and {Hatch}, P. and {Haungs}, A. and {H{\"a}ussler}, J. and {Helbing}, K. and {Hellrung}, J. and {Henke}, B. and {Hennig}, L. and {Henningsen}, F. and {Heuermann}, L. and {Hewett}, R. and {Heyer}, N. and {Hickford}, S. and {Hidvegi}, A. and {Hill}, C. and {Hill}, G.~C. and {Hmaid}, R. and {Hoffman}, K.~D. and {Hooper}, D. and {Hori}, S. and {Hoshina}, K. and {Hostert}, M. and {Hou}, W. and {Hrywniak}, M. and {Huber}, T. and {Hultqvist}, K. and {Hymon}, K. and {Ishihara}, A. and {Iwakiri}, W. and {Jacquart}, M. and {Jain}, S. and {Janik}, O. and {Jansson}, M. and {Jeong}, M. and {Jin}, M. and {Kamp}, N. and {Kang}, D. and {Kang}, W. and {Kang}, X. and {Kappes}, A. and {Kardum}, L. and {Karg}, T. and {Karl}, M. and {Karle}, A. and {Katil}, A. and {Kauer}, M. and {Kelley}, J.~L. and {Khanal}, M. and {Khatee Zathul}, A. and {Kheirandish}, A. and {Kimku}, H. and {Kiryluk}, J. and {Klein}, C. and {Klein}, S.~R. and {Kobayashi}, Y. and {Kochocki}, A. and {Koirala}, R. and {Kolanoski}, H. and {Kontrimas}, T. and {K{\"o}pke}, L. and {Kopper}, C. and {Koskinen}, D.~J. and {Koundal}, P. and {Kowalski}, M.},
        title = "{Evidence for Neutrino Emission from X-Ray-bright Active Galactic Nuclei with IceCube}",
      journal = {\apjl},
         year = 2026,
        month = mar,
       volume = {1000},
       number = {1},
          eid = {L26},
        pages = {L26},
          doi = {10.3847/2041-8213/ae4aad},
archivePrefix = {arXiv},
       eprint = {2510.13403},
 primaryClass = {astro-ph.HE},
       adsurl = {https://ui.adsabs.harvard.edu/abs/2026ApJ..1000L..26A}
}

@ARTICLE{IceCube2022Sci...378..538I,
       author = {{IceCube Collaboration} and {Abbasi}, R. and {Ackermann}, M. and {Adams}, J. and {Aguilar}, J.~A. and {Ahlers}, M. and {Ahrens}, M. and {Alameddine}, J.~M. and {Alispach}, C. and {Alves}, Jr., A.~A. and {Amin}, N.~M. and {Andeen}, K. and {Anderson}, T. and {Anton}, G. and {Arg{\"u}elles}, C. and {Ashida}, Y. and {Axani}, S. and {Bai}, X. and {Balagopal}, A.~V. and {Barbano}, V.~A. and {Barwick}, S.~W. and {Bastian}, B. and {Basu}, V. and {Baur}, S. and {Bay}, R. and {Beatty}, J.~J. and {Becker}, K.-H. and {Becker Tjus}, J. and {Bellenghi}, C. and {Benzvi}, S. and {Berley}, D. and {Bernardini}, E. and {Besson}, D.~Z. and {Binder}, G. and {Bindig}, D. and {Blaufuss}, E. and {Blot}, S. and {Boddenberg}, M. and {Bontempo}, F. and {Borowka}, J. and {B{\"o}ser}, S. and {Botner}, O. and {B{\"o}ttcher}, J. and {Bourbeau}, E. and {Bradascio}, F. and {Braun}, J. and {Brinson}, B. and {Bron}, S. and {Brostean-Kaiser}, J. and {Browne}, S. and {Burgman}, A. and {Burley}, R.~T. and {Busse}, R.~S. and {Campana}, M.~A. and {Carnie-Bronca}, E.~G. and {Chen}, C. and {Chen}, Z. and {Chirkin}, D. and {Choi}, K. and {Clark}, B.~A. and {Clark}, K. and {Classen}, L. and {Coleman}, A. and {Collin}, G.~H. and {Conrad}, J.~M. and {Coppin}, P. and {Correa}, P. and {Cowen}, D.~F. and {Cross}, R. and {Dappen}, C. and {Dave}, P. and {de Clercq}, C. and {Delaunay}, J.~J. and {Delgado L{\'o}pez}, D. and {Dembinski}, H. and {Deoskar}, K. and {Desai}, A. and {Desiati}, P. and {de Vries}, K.~D. and {de Wasseige}, G. and {de With}, M. and {Deyoung}, T. and {Diaz}, A. and {D{\'\i}az-V{\'e}lez}, J.~C. and {Dittmer}, M. and {Dujmovic}, H. and {Dunkman}, M. and {Duvernois}, M.~A. and {Dvorak}, E. and {Ehrhardt}, T. and {Eller}, P. and {Engel}, R. and {Erpenbeck}, H. and {Evans}, J. and {Evenson}, P.~A. and {Fan}, K.~L. and {Fazely}, A.~R. and {Fedynitch}, A. and {Feigl}, N. and {Fiedlschuster}, S. and {Fienberg}, A.~T. and {Filimonov}, K. and {Finley}, C. and {Fischer}, L. and {Fox}, D. and {Franckowiak}, A. and {Friedman}, E. and {Fritz}, A. and {F{\"u}rst}, P. and {Gaisser}, T.~K. and {Gallagher}, J. and {Ganster}, E. and {Garcia}, A. and {Garrappa}, S. and {Gerhardt}, L. and {Ghadimi}, A. and {Glaser}, C. and {Glauch}, T. and {Gl{\"u}senkamp}, T. and {Goldschmidt}, A. and {Gonzalez}, J.~G. and {Goswami}, S. and {Grant}, D. and {Gr{\'e}goire}, T. and {Griswold}, S. and {G{\"u}nther}, C. and {Gutjahr}, P. and {Haack}, C. and {Hallgren}, A. and {Halliday}, R. and {Halve}, L. and {Halzen}, F. and {Hanson}, M. Ha Minh K. and {Hardin}, J. and {Harnisch}, A.~A. and {Haungs}, A. and {Hebecker}, D. and {Helbing}, K. and {Henningsen}, F. and {Hettinger}, E.~C. and {Hickford}, S. and {Hignight}, J. and {Hill}, C. and {Hill}, G.~C. and {Hoffman}, K.~D. and {Hoffmann}, R. and {Hokanson-Fasig}, B. and {Hoshina}, K. and {Huang}, F. and {Huber}, M. and {Huber}, T. and {Hultqvist}, K. and {H{\"u}nnefeld}, M. and {Hussain}, R. and {Hymon}, K. and {in}, S. and {Iovine}, N. and {Ishihara}, A. and {Jansson}, M. and {Japaridze}, G.~S. and {Jeong}, M. and {Jin}, M. and {Jones}, B.~J.~P. and {Kang}, D. and {Kang}, W. and {Kang}, X. and {Kappes}, A. and {Kappesser}, D. and {Kardum}, L. and {Karg}, T. and {Karl}, M. and {Karle}, A. and {Katz}, U. and {Kauer}, M. and {Kellermann}, M. and {Kelley}, J.~L. and {Kheirandish}, A. and {Kin}, K. and {Kintscher}, T. and {Kiryluk}, J. and {Klein}, S.~R. and {Koirala}, R. and {Kolanoski}, H. and {Kontrimas}, T. and {K{\"o}pke}, L. and {Kopper}, C. and {Kopper}, S. and {Koskinen}, D.~J. and {Koundal}, P. and {Kovacevich}, M. and {Kowalski}, M. and {Kozynets}, T. and {Kun}, E. and {Kurahashi}, N. and {Lad}, N. and {Lagunas Gualda}, C. and {Lanfranchi}, J.~L. and {Larson}, M.~J. and {Lauber}, F. and {Lazar}, J.~P.},
        title = "{Evidence for neutrino emission from the nearby active galaxy NGC 1068}",
      journal = {Science},
         year = 2022,
        month = nov,
       volume = {378},
       number = {6619},
        pages = {538-543},
          doi = {10.1126/science.abg3395},
archivePrefix = {arXiv},
       eprint = {2211.09972},
 primaryClass = {astro-ph.HE},
       adsurl = {https://ui.adsabs.harvard.edu/abs/2022Sci...378..538I}
}

@ARTICLE{IceCube2020PhRvL.124e1103A,
       author = {{Aartsen}, M.~G. and {Ackermann}, M. and {Adams}, J. and {Aguilar}, J.~A. and {Ahlers}, M. and {Ahrens}, M. and {Alispach}, C. and {Andeen}, K. and {Anderson}, T. and {Ansseau}, I. and {Anton}, G. and {Arg{\"u}elles}, C. and {Auffenberg}, J. and {Axani}, S. and {Backes}, P. and {Bagherpour}, H. and {Bai}, X. and {Balagopal}, A. and {Barbano}, A. and {Barwick}, S.~W. and {Bastian}, B. and {Baum}, V. and {Baur}, S. and {Bay}, R. and {Beatty}, J.~J. and {Becker}, K.-H. and {Becker Tjus}, J. and {BenZvi}, S. and {Berley}, D. and {Bernardini}, E. and {Besson}, D.~Z. and {Binder}, G. and {Bindig}, D. and {Blaufuss}, E. and {Blot}, S. and {Bohm}, C. and {B{\"o}rner}, M. and {B{\"o}ser}, S. and {Botner}, O. and {B{\"o}ttcher}, J. and {Bourbeau}, E. and {Bourbeau}, J. and {Bradascio}, F. and {Braun}, J. and {Bron}, S. and {Brostean-Kaiser}, J. and {Burgman}, A. and {Buscher}, J. and {Busse}, R.~S. and {Carver}, T. and {Chen}, C. and {Cheung}, E. and {Chirkin}, D. and {Choi}, S. and {Clark}, K. and {Classen}, L. and {Coleman}, A. and {Collin}, G.~H. and {Conrad}, J.~M. and {Coppin}, P. and {Correa}, P. and {Cowen}, D.~F. and {Cross}, R. and {Dave}, P. and {De Clercq}, C. and {DeLaunay}, J.~J. and {Dembinski}, H. and {Deoskar}, K. and {De Ridder}, S. and {Desiati}, P. and {de Vries}, K.~D. and {de Wasseige}, G. and {de With}, M. and {DeYoung}, T. and {Diaz}, A. and {D{\'\i}az-V{\'e}lez}, J.~C. and {Dujmovic}, H. and {Dunkman}, M. and {Dvorak}, E. and {Eberhardt}, B. and {Ehrhardt}, T. and {Eller}, P. and {Engel}, R. and {Evenson}, P.~A. and {Fahey}, S. and {Fazely}, A.~R. and {Felde}, J. and {Filimonov}, K. and {Finley}, C. and {Fox}, D. and {Franckowiak}, A. and {Friedman}, E. and {Fritz}, A. and {Gaisser}, T.~K. and {Gallagher}, J. and {Ganster}, E. and {Garrappa}, S. and {Gerhardt}, L. and {Ghorbani}, K. and {Glauch}, T. and {Gl{\"u}senkamp}, T. and {Goldschmidt}, A. and {Gonzalez}, J.~G. and {Grant}, D. and {Griffith}, Z. and {Griswold}, S. and {G{\"u}nder}, M. and {G{\"u}nd{\"u}z}, M. and {Haack}, C. and {Hallgren}, A. and {Halliday}, R. and {Halve}, L. and {Halzen}, F. and {Hanson}, K. and {Haungs}, A. and {Hebecker}, D. and {Heereman}, D. and {Heix}, P. and {Helbing}, K. and {Hellauer}, R. and {Henningsen}, F. and {Hickford}, S. and {Hignight}, J. and {Hill}, G.~C. and {Hoffman}, K.~D. and {Hoffmann}, R. and {Hoinka}, T. and {Hokanson-Fasig}, B. and {Hoshina}, K. and {Huang}, F. and {Huber}, M. and {Huber}, T. and {Hultqvist}, K. and {H{\"u}nnefeld}, M. and {Hussain}, R. and {In}, S. and {Iovine}, N. and {Ishihara}, A. and {Japaridze}, G.~S. and {Jeong}, M. and {Jero}, K. and {Jones}, B.~J.~P. and {Jonske}, F. and {Joppe}, R. and {Kang}, D. and {Kang}, W. and {Kappes}, A. and {Kappesser}, D. and {Karg}, T. and {Karl}, M. and {Karle}, A. and {Katz}, U. and {Kauer}, M. and {Kelley}, J.~L. and {Kheirandish}, A. and {Kim}, J. and {Kintscher}, T. and {Kiryluk}, J. and {Kittler}, T. and {Klein}, S.~R. and {Koirala}, R. and {Kolanoski}, H. and {K{\"o}pke}, L. and {Kopper}, C. and {Kopper}, S. and {Koskinen}, D.~J. and {Kowalski}, M. and {Krings}, K. and {Kr{\"u}ckl}, G. and {Kulacz}, N. and {Kurahashi}, N. and {Kyriacou}, A. and {Labare}, M. and {Lanfranchi}, J.~L. and {Larson}, M.~J. and {Lauber}, F. and {Lazar}, J.~P. and {Leonard}, K. and {Leszczy{\'n}ska}, A. and {Leuermann}, M. and {Liu}, Q.~R. and {Lohfink}, E. and {Lozano Mariscal}, C.~J. and {Lu}, L. and {Lucarelli}, F. and {L{\"u}nemann}, J. and {Luszczak}, W. and {Lyu}, Y. and {Ma}, W.~Y. and {Madsen}, J. and {Maggi}, G. and {Mahn}, K.~B.~M. and {Makino}, Y. and {Mallik}, P. and {Mallot}, K. and {Mancina}, S. and {Mari{\textcommabelow s}}, I.~C. and {Maruyama}, R. and {Mase}, K. and {Matis}, H.~S.},
        title = "{Time-Integrated Neutrino Source Searches with 10 Years of IceCube Data}",
      journal = {\prl},
         year = 2020,
        month = feb,
       volume = {124},
       number = {5},
          eid = {051103},
        pages = {051103},
          doi = {10.1103/PhysRevLett.124.051103},
archivePrefix = {arXiv},
       eprint = {1910.08488},
 primaryClass = {astro-ph.HE},
       adsurl = {https://ui.adsabs.harvard.edu/abs/2020PhRvL.124e1103A}
}

@ARTICLE{delPalacio2025A&A...701A..41D,
       author = {{del Palacio}, S. and {Yang}, C. and {Aalto}, S. and {Ricci}, C. and {Lankhaar}, B. and {K{\"o}nig}, S. and {Becker Tjus}, J. and {Magno}, M. and {Smith}, K.~L. and {Yang}, J. and {Barcos-Mu{\~n}oz}, L. and {Combes}, F. and {Linden}, S. and {Henkel}, C. and {Mangum}, J.~G. and {Mart{\'\i}n}, S. and {Olander}, G. and {Privon}, G. and {Wethers}, C. and {Baczko}, A.-K. and {Beswick}, R.~J. and {Garc{\'\i}a-Bernete}, I. and {Garc{\'\i}a-Burillo}, S. and {Gonz{\'a}lez-Alfonso}, E. and {Gorski}, M. and {Imanishi}, M. and {Izumi}, T. and {Muller}, S. and {Nishimura}, Y. and {Pereira-Santaella}, M. and {van der Werf}, P.~P.},
        title = "{Millimeter emission from supermassive black hole coronae}",
      journal = {\aap},
         year = 2025,
        month = sep,
       volume = {701},
          eid = {A41},
        pages = {A41},
          doi = {10.1051/0004-6361/202554936},
archivePrefix = {arXiv},
       eprint = {2504.07762},
 primaryClass = {astro-ph.HE},
       adsurl = {https://ui.adsabs.harvard.edu/abs/2025A&A...701A..41D}
}

@ARTICLE{Michiyama2023PASJ...75..874M,
       author = {{Michiyama}, Tomonari and {Inoue}, Yoshiyuki and {Doi}, Akihiro},
        title = "{The centimeter-to-submillimeter broad-band radio spectrum of the central compact component in a nearby type-II Seyfert galaxy NGC 1068}",
      journal = {\pasj},
         year = 2023,
        month = oct,
       volume = {75},
       number = {5},
        pages = {874-882},
          doi = {10.1093/pasj/psad044},
archivePrefix = {arXiv},
       eprint = {2306.15950},
 primaryClass = {astro-ph.GA},
       adsurl = {https://ui.adsabs.harvard.edu/abs/2023PASJ...75..874M}
}

@ARTICLE{Inoue2020ApJ...891L..33I,
       author = {{Inoue}, Yoshiyuki and {Khangulyan}, Dmitry and {Doi}, Akihiro},
        title = "{On the Origin of High-energy Neutrinos from NGC 1068: The Role of Nonthermal Coronal Activity}",
      journal = {\apjl},
         year = 2020,
        month = mar,
       volume = {891},
       number = {2},
          eid = {L33},
        pages = {L33},
          doi = {10.3847/2041-8213/ab7661},
archivePrefix = {arXiv},
       eprint = {1909.02239},
 primaryClass = {astro-ph.HE},
       adsurl = {https://ui.adsabs.harvard.edu/abs/2020ApJ...891L..33I}
}

@ARTICLE{Doi2016PASJ...68...56D,
       author = {{Doi}, Akihiro and {Inoue}, Yoshiyuki},
        title = "{High-frequency excess in the radio continuum spectrum of the type-1 Seyfert galaxy NGC 985}",
      journal = {\pasj},
         year = 2016,
        month = aug,
       volume = {68},
       number = {4},
          eid = {56},
        pages = {56},
          doi = {10.1093/pasj/psw052},
archivePrefix = {arXiv},
       eprint = {1605.07518},
 primaryClass = {astro-ph.GA},
       adsurl = {https://ui.adsabs.harvard.edu/abs/2016PASJ...68...56D}
}

@ARTICLE{Inoue2024PASJ...76..996I,
       author = {{Inoue}, Yoshiyuki and {Takasao}, Shinsuke and {Khangulyan}, Dmitry},
        title = "{Upper limit on the coronal cosmic ray energy budget in Seyfert galaxies}",
      journal = {\pasj},
         year = 2024,
        month = oct,
       volume = {76},
       number = {5},
        pages = {996-1001},
          doi = {10.1093/pasj/psae065},
archivePrefix = {arXiv},
       eprint = {2401.07580},
 primaryClass = {astro-ph.HE},
       adsurl = {https://ui.adsabs.harvard.edu/abs/2024PASJ...76..996I}
}

@ARTICLE{Haardt1991ApJ...380L..51H,
       author = {{Haardt}, F. and {Maraschi}, L.},
        title = "{A Two-Phase Model for the X-Ray Emission from Seyfert Galaxies}",
      journal = {\apjl},
         year = 1991,
        month = oct,
       volume = {380},
        pages = {L51},
          doi = {10.1086/186171},
       adsurl = {https://ui.adsabs.harvard.edu/abs/1991ApJ...380L..51H}
}

@ARTICLE{Liska2022ApJ...935L...1L,
       author = {{Liska}, M.~T.~P. and {Musoke}, G. and {Tchekhovskoy}, A. and {Porth}, O. and {Beloborodov}, A.~M.},
        title = "{Formation of Magnetically Truncated Accretion Disks in 3D Radiation-transport Two-temperature GRMHD Simulations}",
      journal = {\apjl},
         year = 2022,
        month = aug,
       volume = {935},
       number = {1},
          eid = {L1},
        pages = {L1},
          doi = {10.3847/2041-8213/ac84db},
archivePrefix = {arXiv},
       eprint = {2201.03526},
 primaryClass = {astro-ph.HE},
       adsurl = {https://ui.adsabs.harvard.edu/abs/2022ApJ...935L...1L}
}

@ARTICLE{Liu2002ApJ...572L.173L,
       author = {{Liu}, B.~F. and {Mineshige}, S. and {Shibata}, K.},
        title = "{A Simple Model for a Magnetic Reconnection-heated Corona}",
      journal = {\apjl},
         year = 2002,
        month = jun,
       volume = {572},
       number = {2},
        pages = {L173-L176},
          doi = {10.1086/341877},
archivePrefix = {arXiv},
       eprint = {astro-ph/0205257},
 primaryClass = {astro-ph},
       adsurl = {https://ui.adsabs.harvard.edu/abs/2002ApJ...572L.173L}
}

@ARTICLE{Ricci2018MNRAS.480.1819R,
       author = {{Ricci}, C. and {Ho}, L.~C. and {Fabian}, A.~C. and {Trakhtenbrot}, B. and {Koss}, M.~J. and {Ueda}, Y. and {Lohfink}, A. and {Shimizu}, T. and {Bauer}, F.~E. and {Mushotzky}, R. and {Schawinski}, K. and {Paltani}, S. and {Lamperti}, I. and {Treister}, E. and {Oh}, K.},
        title = "{BAT AGN Spectroscopic Survey - XII. The relation between coronal properties of active galactic nuclei and the Eddington ratio}",
      journal = {\mnras},
         year = 2018,
        month = oct,
       volume = {480},
       number = {2},
        pages = {1819-1830},
          doi = {10.1093/mnras/sty1879},
archivePrefix = {arXiv},
       eprint = {1809.04076},
 primaryClass = {astro-ph.HE},
       adsurl = {https://ui.adsabs.harvard.edu/abs/2018MNRAS.480.1819R}
}

@article{Inoue2018,
  author = {Inoue, Yoshiyuki and Doi, Akihiro},
  title = {Detection of Coronal Magnetic Activity in Nearby Active Supermassive Black Holes},
  journal = {\apj},
  volume = {869},
  number = {2},
  pages = {114},
  year = {2018},
  doi = {10.3847/1538-4357/aaeb95}
}

@ARTICLE{Inoue2008,
  author = {{Inoue}, Yoshiyuki and {Totani}, Tomonori and {Ueda}, Yoshihiro},
  title = {The Cosmic MeV Gamma-Ray Background and Hard X-Ray Spectra of Active Galactic Nuclei: Implications for the Origin of Hot AGN Coronae},
  journal = {\apjl},
  year = {2008},
  volume = {672},
  number = {1},
  pages = {L5--L8},
  doi = {10.1086/525848}
}

@ARTICLE{Kafexhiu2019,
  author = {{Kafexhiu}, E. and {Aharonian}, F. and {Barkov}, M.},
  title = {Nuclear $\gamma$-ray Emission from Very Hot Accretion Flows},
  journal = {\aap},
  year = {2019},
  volume = {623},
  eid = {A174},
  pages = {A174},
  doi = {10.1051/0004-6361/201833948}
}

@ARTICLE{Yuan2014,
  author = {{Yuan}, Feng and {Narayan}, Ramesh},
  title = {Hot Accretion Flows Around Black Holes},
  journal = {\araa},
  year = {2014},
  volume = {52},
  pages = {529--588},
  doi = {10.1146/annurev-astro-082812-141003}
}

@ARTICLE{Nikolajuk2004,
  author = {{Nikolajuk}, M. and {Papadakis}, I. E. and {Czerny}, B.},
  title = {Black Hole Mass Estimation from X-Ray Variability Measurements in Active Galactic Nuclei},
  journal = {\mnras},
  year = {2004},
  volume = {350},
  number = {2},
  pages = {L26--L30},
  doi = {10.1111/j.1365-2966.2004.07829.x}
}

@ARTICLE{Markowitz2009,
  author = {{Markowitz}, A.},
  title = {The X-Ray Power Spectral Density Function and Black Hole Mass Estimate for the Seyfert Active Galactic Nucleus IC 4329a},
  journal = {\apj},
  year = {2009},
  volume = {698},
  number = {2},
  pages = {1740--1748},
  doi = {10.1088/0004-637X/698/2/1740}
}

@article{Ozel2000,
  author  = {\"Ozel, Feryal and Psaltis, Dimitrios and Narayan, Ramesh},
  title   = {Hybrid Thermal-Nonthermal Synchrotron Emission from Hot Accretion Flows},
  journal = {\apj},
  volume  = {541},
  number  = {1},
  pages   = {234--249},
  year    = {2000},
  doi     = {10.1086/309396}
}

@article{Aharonian2010,
  author  = {Aharonian, F. A. and Kelner, S. R. and Prosekin, A. Y.},
  title   = {Angular, Spectral, and Time Distributions of Highest Energy Protons and Associated Secondary Gamma Rays and Neutrinos Propagating through Extragalactic Magnetic and Radiation Fields},
  journal = {\prd},
  volume  = {82},
  pages   = {043002},
  year    = {2010},
  doi     = {10.1103/PhysRevD.82.043002}
}

@book{Longair2011,
  author = {Malcolm S. Longair},
  title = {High Energy Astrophysics},
  edition = {3},
  year = {2011},
  publisher = {Cambridge University Press}
}

@ARTICLE{Kellermann1989,
       author = {{Kellermann}, K.~I. and {Sramek}, R. and {Schmidt}, M. and {Shaffer}, D.~B. and {Green}, R.},
        title = "{VLA observations of objects in the Palomar Bright Quasar Survey}",
      journal = {\aj}, year = 1989, month = oct, volume = {98}, pages = {1195},
          doi = {10.1086/115207}
}

@ARTICLE{Panessa2019,
       author = {{Panessa}, F. and {Baldi}, R.~D. and {Laor}, A. and {Padovani}, P. and {Behar}, E. and {McHardy}, I.},
        title = "{The origin of radio emission from radio-quiet active galactic nuclei}",
      journal = {Nature Astronomy}, year = 2019, month = apr, volume = {3}, pages = {387-396},
          doi = {10.1038/s41550-019-0765-4},
       eprint = {1902.05917}, archivePrefix = {arXiv}
}

@ARTICLE{Galeev1979,
       author = {{Galeev}, A.~A. and {Rosner}, R. and {Vaiana}, G.~S.},
        title = "{Structured coronae of accretion disks}",
      journal = {\apj}, year = 1979, month = apr, volume = {229}, pages = {318-326},
          doi = {10.1086/156957}
}

@ARTICLE{DiMatteo1998,
       author = {{Di Matteo}, T.},
        title = "{Magnetic reconnection: flares and coronal heating in active galactic nuclei}",
      journal = {\mnras}, year = 1998, month = aug, volume = {299}, pages = {L15-L20},
          doi = {10.1046/j.1365-8711.1998.01950.x},
       eprint = {astro-ph/9805347}, archivePrefix = {arXiv}
}

@ARTICLE{MerloniFabian2001,
       author = {{Merloni}, A. and {Fabian}, A.~C.},
        title = "{Accretion disc coronae as magnetic reservoirs}",
      journal = {\mnras}, year = 2001, month = mar, volume = {321}, number = {3}, pages = {549-552},
          doi = {10.1046/j.1365-8711.2001.04060.x},
       eprint = {astro-ph/0009498}, archivePrefix = {arXiv}
}

@ARTICLE{Jiang2014,
       author = {{Jiang}, Yan-Fei and {Stone}, James M. and {Davis}, Shane W.},
        title = "{Radiation Magnetohydrodynamic Simulations of the Formation of Hot Accretion Disk Coronae}",
      journal = {\apj}, year = 2014, month = apr, volume = {784}, number = {2}, eid = {169}, pages = {169},
          doi = {10.1088/0004-637X/784/2/169},
       eprint = {1402.2979}, archivePrefix = {arXiv}
}

@ARTICLE{Vardi2026,
       author = {{Vardi}, Gal and {Behar}, Ehud and {Gu}, Liyi and {Kaastra}, Jelle and {Guainazzi}, Matteo and {Mehdipour}, Missagh and {Fukumura}, Keigo and {Miller}, Jon and {Laor}, Ari and {Kara}, Erin and {Eckart}, Megan E. and {Mizumoto}, Misaki and {Panagiotou}, Christos and {Li}, Chen and {Ogawa}, Shoji and {Signorini}, Matilde and {Zhao}, Keqin},
        title = "{Observation of a Solar-like Magnetic Reconnection Event in an AGN Corona with XRISM}",
      journal = {\apjl}, year = 2026, month = aug, volume = {1007}, number = {1}, eid = {L23}, pages = {L23},
          doi = {10.3847/2041-8213/ae8f44},
       eprint = {2606.25636}, archivePrefix = {arXiv}
}

@ARTICLE{Behar2015,
       author = {{Behar}, Ehud and {Baldi}, Ranieri D. and {Laor}, Ari and {Horesh}, Assaf and {Stevens}, Jamie and {Tzioumis}, Tasso},
        title = "{Discovery of millimetre-wave excess emission in radio-quiet active galactic nuclei}",
      journal = {\mnras}, year = 2015, month = jul, volume = {451}, number = {1}, pages = {517-526},
          doi = {10.1093/mnras/stv988}, eprint = {1504.01226}, archivePrefix = {arXiv}
}

@ARTICLE{Kawamuro2022,
       author = {{Kawamuro}, Taiki and {Ricci}, Claudio and {Imanishi}, Masatoshi and {Mushotzky}, Richard F. and others},
        title = "{BASS XXXII: Studying the Nuclear Millimeter-wave Continuum Emission of AGNs with ALMA at Scales $\lesssim$100-200 pc}",
      journal = {\apj}, year = 2022, month = oct, volume = {938}, number = {1}, eid = {87}, pages = {87},
          doi = {10.3847/1538-4357/ac8794}, eprint = {2208.03880}, archivePrefix = {arXiv}
}

@ARTICLE{Behar2018,
       author = {{Behar}, Ehud and {Vogel}, Stuart and {Baldi}, Ranieri D. and {Smith}, Krista L. and {Mushotzky}, Richard F.},
        title = "{The mm-wave compact component of an AGN}",
      journal = {\mnras}, year = 2018, month = jul, volume = {478}, number = {1}, pages = {399-406},
          doi = {10.1093/mnras/sty850}, eprint = {1803.06877}, archivePrefix = {arXiv}
}

@ARTICLE{Ricci2023,
       author = {{Ricci}, Claudio and {Chang}, Chin-Shin and {Kawamuro}, Taiki and others},
        title = "{A Tight Correlation between Millimeter and X-Ray Emission in Accreting Massive Black Holes from $\lesssim$100 mas Resolution ALMA Observations}",
      journal = {\apjl}, year = 2023, month = jul, volume = {952}, number = {2}, eid = {L28}, pages = {L28},
          doi = {10.3847/2041-8213/acda27}, eprint = {2306.04679}, archivePrefix = {arXiv}
}

@ARTICLE{Shablovinskaya2024,
       author = {{Shablovinskaya}, E. and {Ricci}, C. and {Chang}, C.-S. and others},
        title = "{Joint ALMA/X-ray monitoring of the radio-quiet type 1 active galactic nucleus IC 4329A}",
      journal = {\aap}, year = 2024, month = oct, volume = {690}, eid = {A232}, pages = {A232},
          doi = {10.1051/0004-6361/202450133}, eprint = {2403.19524}, archivePrefix = {arXiv}
}

@ARTICLE{Michiyama2024,
       author = {{Michiyama}, Tomonari and {Inoue}, Yoshiyuki and {Doi}, Akihiro and others},
        title = "{ALMA Confirmation of Millimeter Time Variability in the Gamma-Ray Detected Seyfert Galaxy GRS 1734-292}",
      journal = {\apj}, year = 2024, month = apr, volume = {965}, number = {1}, eid = {68}, pages = {68},
          doi = {10.3847/1538-4357/ad2fae}, eprint = {2404.00647}, archivePrefix = {arXiv}
}

@ARTICLE{Jana2025,
       author = {{Jana}, Arghajit and {Ricci}, Claudio and {Venselaar}, Sophie M. and others},
        title = "{ALMA observation of an evolving magnetized corona in the radio-quiet changing-state active galactic nucleus NGC 1566}",
      journal = {\aap}, year = 2025, month = jul, volume = {699}, eid = {A62}, pages = {A62},
          doi = {10.1051/0004-6361/202554491}, eprint = {2505.13242}, archivePrefix = {arXiv}
}

@ARTICLE{Venselaar2026,
   author = {{Venselaar}, Sophie M. and {Ricci}, Claudio and {del Palacio}, Santiago and
             {Gupta}, Kriti K. and {Chang}, Chin-Shin and {Serafinelli}, Roberto and
             {Magno}, Macon A. and {Mushotzky}, Richard and {Shablovinskaya}, Elena and
             {Kawamuro}, Taiki and {Treister}, Ezequiel and {Elford}, Jacob S. and
             {Aalto}, Susanne and {Privon}, George C. and {Koss}, Michael J.},
    title = "{The Millimeter/X-Ray Relation in Rapidly Accreting Supermassive Black Holes at $z<0.16$}",
  journal = {\apj}, year = 2026, volume = {1005}, number = {1}, eid = {48}, pages = {48},
      doi = {10.3847/1538-4357/ae6da8},
archivePrefix = {arXiv}, eprint = {2605.15313}, primaryClass = {astro-ph.HE}
}

@ARTICLE{VenselaarPrep,
     author = {{Venselaar}, Sophie M. and {Ricci}, Claudio and {Inoue}, Yoshiyuki and others},
      title = "{Nuclear Millimeter Continuum Emission in Radio-Quiet Active Galactic Nuclei: an ALMA Spectral and Variability Study}",
    journal = {\apj}, year = 2026, volume = {in press},
        doi = {10.3847/1538-4357/aeba8b},
     eprint = {2610.30286}, archivePrefix = {arXiv}
}

@ARTICLE{Fabian2017,
       author = {{Fabian}, A.~C. and {Lohfink}, A. and {Belmont}, R. and {Malzac}, J. and {Coppi}, P.},
        title = "{Properties of AGN coronae in the NuSTAR era - II. Hybrid plasma}",
      journal = {\mnras}, year = 2017, month = may, volume = {467}, number = {3}, pages = {2566-2570},
          doi = {10.1093/mnras/stx221}, eprint = {1701.06774}, archivePrefix = {arXiv}
}

@ARTICLE{Groselj2026,
       author = {{Gro{\v{s}}elj}, Daniel and {Philippov}, Alexander and {Beloborodov}, Andrei M. and {Mushotzky}, Richard},
        title = "{High-energy Emission from Turbulent Electron--Ion Coronae of Accreting Black Holes}",
      journal = {\apj}, year = 2026, month = apr, volume = {1001}, number = {1}, eid = {64}, pages = {64},
          doi = {10.3847/1538-4357/ae50fc},
       eprint = {2601.00518}, archivePrefix = {arXiv}
}

@ARTICLE{Inoue2014,
       author = {{Inoue}, Yoshiyuki and {Doi}, Akihiro},
        title = "{Unveiling the Nature of Coronae in Active Galactic Nuclei through Submillimeter Observations}",
      journal = {\pasj}, year = 2014, month = dec, volume = {66}, number = {6}, eid = {L8}, pages = {L8},
          doi = {10.1093/pasj/psu079}, eprint = {1411.2334}, archivePrefix = {arXiv}
}

@ARTICLE{BlandfordKonigl1979,
       author = {{Blandford}, R.~D. and {K{\"o}nigl}, A.},
        title = "{Relativistic jets as compact radio sources.}",
      journal = {\apj}, year = 1979, month = aug, volume = {232}, pages = {34-48},
          doi = {10.1086/157262}
}

@ARTICLE{RaginskiLaor2016,
       author = {{Raginski}, I. and {Laor}, A.},
        title = "{AGN coronal emission models - I. The predicted radio emission}",
      journal = {\mnras}, year = 2016, month = jun, volume = {459}, number = {2}, pages = {2082-2096},
          doi = {10.1093/mnras/stw772}, eprint = {1604.00646}, archivePrefix = {arXiv}
}

@ARTICLE{Saade2024,
       author = {{Saade}, M. Lynne and {Kaaret}, Philip and {Liodakis}, Ioannis and {Ehlert}, Steven R.},
        title = "{A Comparison of the X-Ray Polarimetric Properties of Stellar and Supermassive Black Holes}",
      journal = {\apj}, year = 2024, month = oct, volume = {974}, number = {1}, eid = {101}, pages = {101},
          doi = {10.3847/1538-4357/ad73a3}, eprint = {2408.12746}, archivePrefix = {arXiv}
}

@ARTICLE{Tagliacozzo2025,
       author = {{Tagliacozzo}, D. and {Bianchi}, S. and {Gianolli}, V. and {Gnarini}, A. and {Marinucci}, A. and {Matt}, G. and {Ursini}, F. and {Zhang}, W.},
        title = "{X-ray polarization in radio-quiet AGN: Insights from the wedge corona model using Monte Carlo simulations}",
      journal = {\aap}, year = 2025, volume = {701}, eid = {A241}, pages = {A241},
          doi = {10.1051/0004-6361/202554138}, eprint = {2508.21203}, archivePrefix = {arXiv}
}

@ARTICLE{Kammoun2026,
       author = {{Kammoun}, E. and {Dov{\v{c}}iak}, M. and {Podgorn{\'y}}, J. and {Papadakis}, I.~E. and {Binas-Valavanis}, V. and {Bianchi}, S. and {Gianolli}, V.~E. and {Ursini}, F. and {Garc{\'\i}a}, J.~A.},
        title = "{Disk Reflection as the Origin of the X-Ray Polarization of NGC 4151 with IXPE}",
      journal = {\apj}, year = 2026, month = sep, volume = {1009}, number = {1}, eid = {33}, pages = {33},
          doi = {10.3847/1538-4357/ae9cad},
       eprint = {2606.08862}, archivePrefix = {arXiv}
}

@ARTICLE{MiniuttiFabian2004,
       author = {{Miniutti}, G. and {Fabian}, A.~C.},
        title = "{A light bending model for the X-ray temporal and spectral properties of accreting black holes}",
      journal = {\mnras}, year = 2004, volume = {349}, number = {4}, pages = {1435-1448},
          doi = {10.1111/j.1365-2966.2004.07611.x}
}

@ARTICLE{Mizumoto2018,
       author = {{Mizumoto}, M. and {Moriyama}, K. and {Ebisawa}, K. and {Mineshige}, S. and {Kawanaka}, N. and {Tsujimoto}, M.},
        title = "{Can the relativistic light-bending model explain X-ray spectral variations of Seyfert galaxies?}",
      journal = {\pasj}, year = 2018, volume = {70}, number = {3}, eid = {42}, pages = {42},
          doi = {10.1093/pasj/psy032}, eprint = {1802.07554}, archivePrefix = {arXiv}
}

@ARTICLE{Buffoli2026,
   author = {{Buffoli}, Fabio},
    title = "{HAMCOR: inferring X-ray coronal geometry from reverberation lags with a Hamiltonian formulation and exact photon transfer in Schwarzschild and Kerr spacetimes}",
  journal = {arXiv e-prints}, year = 2026, eprint = {2607.11805}, archivePrefix = {arXiv}
}

@ARTICLE{Brenneman2014,
   author = {{Brenneman}, L.~W. and {Madejski}, G. and {Fuerst}, F. and {Matt}, G. and {Ballantyne}, D.~R. and {Elvis}, M. and {Boggs}, S.~E. and {Christensen}, F.~E. and {Craig}, W.~W. and {Fabian}, A.~C. and {Grefenstette}, B.~W. and {Hailey}, C.~J. and {Harrison}, F.~A. and {Marinucci}, A. and {Rivers}, E. and {Stern}, D. and {Walton}, D.~J. and {Zhang}, W.~W.},
    title = "{The Broad-band X-Ray Spectrum of IC 4329A from a Joint NuSTAR/Suzaku Observation}",
  journal = {\apj},
     year = 2014,
   volume = {788},
      eid = {61},
    pages = {61},
      doi = {10.1088/0004-637X/788/1/61},
archivePrefix = {arXiv},
   eprint = {1404.7486},
 primaryClass = {astro-ph.HE}
}

@ARTICLE{Magnelli2015,
   author = {{Magnelli}, B. and {Ivison}, R.~J. and {Lutz}, D. and {Valtchanov}, I. and {Farrah}, D. and {Berta}, S. and {Bertoldi}, F. and {Bock}, J. and {Cooray}, A. and {Ibar}, E. and {Karim}, A. and {Le Floc'h}, E. and {Nordon}, R. and {Oliver}, S.~J. and {Page}, M. and {Popesso}, P. and {Pozzi}, F. and {Rigopoulou}, D. and {Riguccini}, L. and {Rodighiero}, G. and {Rosario}, D. and {Roseboom}, I. and {Wang}, L. and {Wuyts}, S.},
    title = "{The far-infrared/radio correlation and radio spectral index of galaxies in the SFR-M$_{*}$ plane up to z $\sim$ 2}",
  journal = {\aap},
     year = 2015,
   volume = {573},
      eid = {A45},
    pages = {A45},
      doi = {10.1051/0004-6361/201424937}
}

@ARTICLE{ForemanMackey2013,
   author = {{Foreman-Mackey}, D. and {Hogg}, D.~W. and {Lang}, D. and {Goodman}, J.},
    title = "{emcee: The MCMC Hammer}",
  journal = {\pasp},
     year = 2013,
   volume = {125},
   number = {925},
    pages = {306},
      doi = {10.1086/670067},
archivePrefix = {arXiv},
   eprint = {1202.3665},
 primaryClass = {astro-ph.IM}
}

@ARTICLE{Oh2018,
   author = {{Oh}, K. and {Koss}, M. and {Markwardt}, C.~B. and {Ricci}, C. and {Mushotzky}, R.~F. and {Gehrels}, N. and others},
    title = "{The 105-Month Swift-BAT All-sky Hard X-Ray Survey}",
  journal = {\apjs},
     year = 2018,
   volume = {235},
   number = {1},
      eid = {4},
    pages = {4},
      doi = {10.3847/1538-4365/aaa7fd},
archivePrefix = {arXiv},
   eprint = {1801.01882},
 primaryClass = {astro-ph.HE}
}

@ARTICLE{Kawamuro2018,
   author = {{Kawamuro}, T. and {Ueda}, Y. and {Shidatsu}, M. and {Hori}, T. and {Morita}, T. and {Negoro}, H. and {Mihara}, T.},
    title = "{The 7-year MAXI/GSC X-Ray Source Catalog in the High Galactic Latitude Sky (3MAXI)}",
  journal = {\apjs},
     year = 2018,
   volume = {238},
   number = {2},
      eid = {32},
    pages = {32},
      doi = {10.3847/1538-4365/aad1ef},
archivePrefix = {arXiv},
   eprint = {1807.00874},
 primaryClass = {astro-ph.HE}
}

@ARTICLE{Ingram2023,
   author = {{Ingram}, A. and others},
    title = "{The X-ray polarization of the Seyfert 1 galaxy IC 4329A}",
  journal = {\mnras}, year = 2023, volume = {525}, number = {4}, pages = {5437--5449},
      doi = {10.1093/mnras/stad2625},
archivePrefix = {arXiv}, eprint = {2305.13028}, primaryClass = {astro-ph.HE}
}

@ARTICLE{BlandfordBegelman1999,
   author = {{Blandford}, R.~D. and {Begelman}, M.~C.},
    title = "{On the fate of gas accreting at a low rate on to a black hole}",
  journal = {\mnras}, year = 1999, volume = {303}, number = {1}, pages = {L1--L5},
      doi = {10.1046/j.1365-8711.1999.02358.x},
archivePrefix = {arXiv}, eprint = {astro-ph/9809083}, primaryClass = {astro-ph}
}

@ARTICLE{Inoue2019,
   author = {{Inoue}, Yoshiyuki and {Khangulyan}, Dmitry and {Inoue}, Susumu and {Doi}, Akihiro},
    title = "{On High-energy Particles in Accretion Disk Coronae of Supermassive Black Holes: Implications for MeV Gamma-rays and High-energy Neutrinos from AGN Cores}",
  journal = {\apj}, year = 2019, volume = {880}, number = {1}, eid = {40}, pages = {40},
      doi = {10.3847/1538-4357/ab2715},
archivePrefix = {arXiv}, eprint = {1904.00554}, primaryClass = {astro-ph.HE}
}

@ARTICLE{Bentz2023,
   author = {{Bentz}, M.~C. and {Onken}, C.~A. and {Street}, R. and {Valluri}, M.},
    title = "{Reverberation Mapping of IC 4329A}",
  journal = {\apj}, year = 2023, volume = {944}, number = {1}, eid = {29}, pages = {29},
      doi = {10.3847/1538-4357/acab62},
archivePrefix = {arXiv}, eprint = {2212.05954}
}

@ARTICLE{Laha2025,
   author = {{Laha}, S. and {Ricci}, C. and {Mather}, J.~C. and {Behar}, E. and
             {Gallo}, L. and {Marin}, F. and {Mbarek}, R. and {Hankla}, A.},
    title = "{X-ray properties of coronal emission in radio quiet active galactic nuclei}",
  journal = {Frontiers in Astronomy and Space Sciences}, year = 2025,
   volume = {11}, eid = {1530392}, pages = {1530392}, doi = {10.3389/fspas.2024.1530392}
}

@ARTICLE{McConnell2000,
   author = {{McConnell}, M.~L. and others},
    title = "{A High-Sensitivity Measurement of the MeV Gamma-Ray Spectrum of Cygnus X-1}",
  journal = {\apj}, year = 2000, volume = {543}, number = {2}, pages = {928--937},
archivePrefix = {arXiv}, eprint = {astro-ph/0001484}
}

@ARTICLE{Bardeen1972,
   author = {{Bardeen}, J.~M. and {Press}, W.~H. and {Teukolsky}, S.~A.},
    title = "{Rotating Black Holes: Locally Nonrotating Frames, Energy Extraction, and Scalar Synchrotron Radiation}",
  journal = {\apj}, year = 1972, volume = {178}, pages = {347--370},
      doi = {10.1086/151796}
}

@ARTICLE{Fabian2015,
   author = {{Fabian}, A.~C. and {Lohfink}, A. and {Kara}, E. and {Parker}, M.~L. and
             {Vasudevan}, R. and {Reynolds}, C.~S.},
    title = "{Properties of AGN coronae in the NuSTAR era}",
  journal = {\mnras},
     year = 2015,
   volume = {451},
    pages = {4375},
      doi = {10.1093/mnras/stv1218},
archivePrefix = {arXiv},
   eprint = {1505.07603}
}

@ARTICLE{Kamraj2022,
   author = {{Kamraj}, N. and {Brightman}, M. and {Harrison}, F.~A. and {Stern}, D. and
             {Garc{\'\i}a}, J.~A. and {Balokovi{\'c}}, M. and {Ricci}, C. and {Koss}, M.~J. and
             {Mej{\'\i}a-Restrepo}, J.~E. and {Oh}, K. and {Powell}, M.~C. and {Urry}, C.~M.},
    title = "{X-Ray Coronal Properties of Swift/BAT-selected Seyfert 1 Active Galactic Nuclei}",
  journal = {\apj},
     year = 2022,
   volume = {927},
      eid = {42},
    pages = {42},
      doi = {10.3847/1538-4357/ac45f6}
}

@ARTICLE{Dai2010,
   author = {{Dai}, X. and {Kochanek}, C.~S. and {Chartas}, G. and {Koz{\l}owski}, S. and
             {Morgan}, C.~W. and {Garmire}, G. and {Agol}, E.},
    title = "{The Sizes of the X-ray and Optical Emission Regions of RXJ 1131-1231}",
  journal = {\apj},
     year = 2010,
   volume = {709},
    pages = {278},
      doi = {10.1088/0004-637X/709/1/278}
}

@ARTICLE{Chartas2016,
   author = {{Chartas}, G. and {Rhea}, C. and {Kochanek}, C. and {Dai}, X. and
             {Morgan}, C. and {Blackburne}, J. and {Chen}, B. and {Mosquera}, A. and
             {MacLeod}, C.},
    title = "{Gravitational lensing size scales for quasars}",
  journal = {Astronomische Nachrichten},
     year = 2016,
   volume = {337},
    pages = {356},
      doi = {10.1002/asna.201612313}
}

@ARTICLE{DeMarco2013,
   author = {{De Marco}, B. and {Ponti}, G. and {Cappi}, M. and {Dadina}, M. and
             {Uttley}, P. and {Cackett}, E.~M. and {Fabian}, A.~C. and {Miniutti}, G.},
    title = "{Discovery of a relation between black hole mass and soft X-ray time lags in active galactic nuclei}",
  journal = {\mnras},
     year = 2013,
   volume = {431},
    pages = {2441},
      doi = {10.1093/mnras/stt339},
archivePrefix = {arXiv},
   eprint = {1201.0196}
}

@ARTICLE{Uttley2014,
   author = {{Uttley}, P. and {Cackett}, E.~M. and {Fabian}, A.~C. and {Kara}, E. and
             {Wilkins}, D.~R.},
    title = "{X-ray reverberation around accreting black holes}",
  journal = {\aapr},
     year = 2014,
   volume = {22},
      eid = {72},
    pages = {72},
      doi = {10.1007/s00159-014-0072-0},
archivePrefix = {arXiv},
   eprint = {1405.6575}
}

@ARTICLE{Mehdipour2018,
  author  = {{Mehdipour}, M. and {Costantini}, E.},
  title   = "{Probing the nature and origin of dust in the reddened quasar IC 4329A with global modelling from X-ray to infrared}",
  journal = {\aap},
  year    = 2018,
  volume  = {619},
  pages   = {A20},
  doi     = {10.1051/0004-6361/201833706}
}

@ARTICLE{Koss2022,
  author  = {{Koss}, Michael J. and {Ricci}, Claudio and {Trakhtenbrot}, Benny and others},
  title   = {{BASS. XXII. The BASS DR2 AGN Catalog and Data}},
  journal = {\apjs},
  year    = {2022},
  volume  = {261},
  number  = {1},
  eid     = {2},
  pages   = {2},
  doi     = {10.3847/1538-4365/ac6c05}
}

@ARTICLE{Ingram2009,
  author  = {{Ingram}, Adam and {Done}, Chris and {Fragile}, P. Chris},
  title   = {{Low-frequency quasi-periodic oscillations spectra and Lense-Thirring precession}},
  journal = {\mnras},
  year    = {2009},
  volume  = {397},
  number  = {1},
  pages   = {L101-L105},
  doi     = {10.1111/j.1745-3933.2009.00693.x}
}

@ARTICLE{Guerras2017,
       author = {{Guerras}, E. and {Dai}, X. and {Steele}, S. and {Liu}, A. and {Kochanek}, C.~S. and {Chartas}, G. and {Morgan}, C.~W. and {Chen}, B.},
        title = "{Extended X-Ray Monitoring of Gravitational Lenses with Chandra and Joint Constraints on X-Ray Emission Regions}",
      journal = {\apj}, year = 2017, month = feb, volume = {836}, number = {2}, eid = {206}, pages = {206},
          doi = {10.3847/1538-4357/aa5728}, eprint = {1609.05192}, archivePrefix = {arXiv}
}

@ARTICLE{Harris2020,
       author = {{Harris}, Charles R. and {Millman}, K. Jarrod and {van der Walt}, St{\'e}fan J. and others},
        title = "{Array programming with NumPy}",
      journal = {\nat},
         year = 2020,
        month = sep,
       volume = {585},
       number = {7825},
        pages = {357-362},
          doi = {10.1038/s41586-020-2649-2}
}

@ARTICLE{Virtanen2020,
       author = {{Virtanen}, Pauli and {Gommers}, Ralf and {Oliphant}, Travis E. and others},
        title = "{SciPy 1.0: fundamental algorithms for scientific computing in Python}",
      journal = {Nature Methods},
         year = 2020,
        month = feb,
       volume = {17},
       number = {3},
        pages = {261-272},
          doi = {10.1038/s41592-019-0686-2}
}

@ARTICLE{Hunter2007,
       author = {{Hunter}, John D.},
        title = "{Matplotlib: A 2D Graphics Environment}",
      journal = {Computing in Science and Engineering},
         year = 2007,
        month = may,
       volume = {9},
       number = {3},
        pages = {90-95},
          doi = {10.1109/MCSE.2007.55}
}

@ARTICLE{Doi2026,
  author = {{Doi}, Akihiro and {Inoue}, Yoshiyuki},
  title = "{A Variable Compact Millimeter Excess in the Type-1 Seyfert Galaxy NGC 985: Implications for a Black-Hole Corona}",
  journal = {arXiv e-prints},
  year = 2026,
  eprint = {2611.17033},
  archivePrefix = {arXiv},
  primaryClass = {astro-ph.HE}
}
\bibliographystyle{aasjournalv7}

\appendix

\section{Electron Distributions and Synchrotron Coefficients}
\label{app:coefficients}

This appendix gives the explicit forms of the electron energy distributions and the synchrotron coefficients used in Section~\ref{sec:numerical_model}, and the power-law coefficients used in the SSA-superposition model of Section~\ref{sec:analytic_model}.

\subsection{Electron Energy Distributions}
\label{app:distributions}

The thermal electrons follow the relativistic Maxwell--J\"uttner distribution,
\begin{equation}
    N_{\rm th}(r,\gamma)\,d\gamma=n_{\rm th}(r)\,\frac{f_{\rm MJ}(r,\gamma)}{\int f_{\rm MJ}(r,\gamma)\,d\gamma}\,d\gamma,\qquad
    f_{\rm MJ}(r,\gamma)=\frac{\gamma^2\beta_v\exp\{-\gamma/\theta_e(r)\}}{\theta_e(r)\,K_2(1/\theta_e(r))},
\end{equation}
where $\beta_v\equiv v/c=\sqrt{1-\gamma^{-2}}$ is the electron velocity in units of $c$ and $K_2$ is the modified Bessel function of the second kind. The explicit normalization ensures that the distribution reproduces the density profile $n_{\rm th}(r)$ at each radius.

The normalization of the non-thermal power law, $N_{\rm pl}(r,\gamma)=C(r)\,\gamma^{-p}$, is set by requiring that the non-thermal electron energy density be a fraction $\eta$ of the total electron energy density,
\begin{equation}
    C(r)=\frac{\eta\,\xi(\theta_e(r))\,n_{\rm th}(r)\,\theta_e(r)}{(1-\eta)\mathcal{J}_p},\label{eq:C_r}
\end{equation}
where
\begin{equation}
    \xi(\theta_e)=\frac{6+15\theta_e}{4+5\theta_e}\label{eq:xi}
\end{equation}
is the relativistic correction factor for the thermal electron energy density \citep{Ozel2000}, evaluated with the local temperature, and
\begin{equation}
    \mathcal{J}_p=\frac{\gamma_{\max}^{2-p}-\gamma_{\min}^{2-p}}{2-p}-\frac{\gamma_{\max}^{1-p}-\gamma_{\min}^{1-p}}{1-p}
\end{equation}
is the kinetic energy integral of the power-law distribution in units of $m_ec^2$, which reduces to $1/[(p-1)(p-2)]$ for $\gamma_{\min}=1$, $\gamma_{\max}\to\infty$, and $p>2$.

\subsection{Synchrotron Emissivity and Absorption}
\label{app:synchrotron}

The characteristic synchrotron frequency of an electron with Lorentz factor $\gamma$ in a field $B$ is $\nu_c(r,\gamma)=3eB(r)\gamma^2/(4\pi m_ec)$. The angle-averaged single-electron emissivity in a randomly oriented field is approximated by \citep{Aharonian2010}
\begin{equation}
    G(x)=\frac{1.808x^{1/3}}{\sqrt{1+3.4x^{2/3}}}\,\frac{1+2.21x^{2/3}+0.347x^{4/3}}{1+1.353x^{2/3}+0.217x^{4/3}}\,e^{-x},\qquad x=\frac{\nu}{\nu_c(r,\gamma)},
\end{equation}
which reproduces the exact function to better than 0.2\% over the entire range of $x$. The emissivities of the thermal and non-thermal electrons are
\begin{equation}
    j_{\nu,\rm th}(r)=\frac{\sqrt{3}e^3B(r)}{4\pi m_ec^2}\int d\gamma\,N_{\rm th}(r,\gamma)\,G(x),\qquad
    j_{\nu,\rm pl}(r)=\frac{\sqrt{3}e^3B(r)}{4\pi m_ec^2}\int d\gamma\,N_{\rm pl}(r,\gamma)\,G(x).
\end{equation}
The absorption coefficient of the thermal electrons follows from Kirchhoff's law, $\alpha_{\nu,\rm th}(r)=j_{\nu,\rm th}(r)/B_\nu(T_e(r))$, where $B_\nu(T_e)$ is the Planck function. For the non-thermal electrons we use the pitch-angle-averaged absorption coefficient of a power-law distribution, Equation~(\ref{eq:absorption}), with the coefficient of \citet{Longair2011} converted to cgs units,
\begin{equation}
    A_\alpha(p)=\frac{\sqrt{3\pi}\,e^3}{16\pi m_e}\left(\frac{3e}{2\pi m_e^3c^5}\right)^{p/2}
    \frac{\Gamma(p/4+1/6)\,\Gamma(p/4+11/6)\,\Gamma(p/4+3/2)}{\Gamma(p/4+2)},\label{eq:A_alpha}
\end{equation}
and with $\kappa(r)$ the normalization of the power-law distribution in terms of the electron energy $E=\gamma m_ec^2$,
\begin{equation}
    \kappa(r)=C(r)\,(m_ec^2)^{p-1}.\label{eq:kappa_def}
\end{equation}
The total coefficients are $j_\nu=j_{\nu,\rm th}+j_{\nu,\rm pl}$ and $\alpha_\nu=\alpha_{\nu,\rm th}+\alpha_{\nu,\rm pl}$.

\subsection{Power-law Coefficients for the SSA-superposition Model}
\label{app:powerlaw}

The SSA-superposition model of Section~\ref{sec:analytic_model} retains only the non-thermal electrons and replaces the full-model integrals above with the closed-form power-law results. The emitted power per unit volume and frequency is
\begin{equation}
    P_{\nu,\rm pl}(r)=4\pi j_{\nu,\rm pl}(r)=2\pi A_p(p)\,\kappa(r)\,B(r)^{(p+1)/2}\,(2\pi\nu)^{-(p-1)/2},
\end{equation}
with
\begin{equation}
    A_p(p)=\frac{\sqrt{3\pi}\,e^3}{4\pi m_ec^2(p+1)}\left(\frac{m_e^3c^5}{3e}\right)^{-(p-1)/2}
    \frac{\Gamma(p/4+19/12)\,\Gamma(p/4-1/12)\,\Gamma(p/4+5/4)}{\Gamma(p/4+7/4)}.
\end{equation}
The corresponding source function, $S_{\nu,\rm pl}=P_{\nu,\rm pl}/(4\pi\alpha_{\nu,\rm pl})$, is
\begin{equation}
    S_{\nu,\rm pl}(r)=A_S(p)\,B(r)^{-1/2}\,\nu^{5/2},\qquad
    A_S(p)=\frac{(2\pi)^{-(p-1)/2}}{2}\,\frac{A_p(p)}{A_\alpha(p)},\label{eq:A_S}
\end{equation}
which is independent of the electron density, as expected for synchrotron self-absorption.

\section{MCMC Priors, Convergence Diagnostics, and Posterior Distributions}
\label{app:mcmc}

\subsection{Priors}
\label{app:priors}
\begin{deluxetable}{lcc}
\tablecaption{Priors for the Corona Fits
\label{tab:priors}}
\tablewidth{0pt}
\tablehead{
\colhead{Parameter} &
\colhead{Three geometries} &
\colhead{Common index}
}
\startdata
$p$                        & $(2.5,\,4)$    & $3$ (fixed) \\
$s$                        & $(-0.5,\,1.5)$ & ---  \\
$w$                        & ---            & $(0,\,1)$ \\
$B_0$ [G]                  & $(1,\,150)$    & $(1,\,150)$\tablenotemark{a} \\
$r_{\rm out}$ [$R_g$]      & $(10,\,400)$   & $(10,\,400)$\tablenotemark{a} \\
$f_{\rm out}$ [mJy]        & ---            & $(0,\,200)$\tablenotemark{b} \\
$\nu_{\rm out}$ [GHz]      & ---            & $(10,\,200)$\tablenotemark{b} \\
\hline
$A_{\rm jet}$ [mJy]        & \multicolumn{2}{c}{$(0,\,10)$} \\
$\alpha_{\rm jet}$         & \multicolumn{2}{c}{$(0,\,2)$} \\
$\theta_{\rm SF}$ [arcsec] & \multicolumn{2}{c}{$(1,\,12)$} \\
$A_{\rm SF,ff}$ [mJy]      & \multicolumn{2}{c}{$(0,\,10)$} \\
$A_{\rm SF,syn}$ [mJy]     & \multicolumn{2}{c}{$(0,\,2)$} \\
\enddata
\tablecomments{All priors are uniform over the ranges shown. ``Three geometries'' refers to the cylindrical, sandwich, and spherical fits, which share identical priors. ``Common index'' refers to the full and SSA model fits of Section~\ref{sec:comparison}, in which $p$ is fixed to 3 and $w_B=w_n\equiv w$.}
\tablenotetext{a}{Sampled in the full-model fit only; in the SSA model fit, $B_0$ and $r_{\rm out}$ (and $B(r_{\rm out})$) are derived from $(w,\,f_{\rm out},\,\nu_{\rm out})$.}
\tablenotetext{b}{SSA-superposition model fit only.}
\end{deluxetable}
Table~\ref{tab:priors} lists the uniform priors adopted for the five fits: the three geometries of Section~\ref{sec:fitting_results} and the cylindrical and SSA model fits with the common radial index of Section~\ref{sec:comparison}. The upper bound $s\le1.5$ ensures $w_n\ge0$ in Equation~(\ref{eq:selfsimilar}). The prior on $w$ is the same for the two fits of Section~\ref{sec:comparison}, so that their comparison is not affected by the prior.

\subsection{Convergence Diagnostics}\label{app:mcmc_diagnostics}
For all six models, we use 40 walkers, discard the first $10^4$ steps of each chain, and thin the remainder by a factor of 50. Sampling was continued until the chain length exceeded $50\tau_{\rm max}$, where $\tau_{\rm max}$ is the largest integrated autocorrelation time among the parameters, and the adopted burn-in exceeds $2\tau_{\rm max}$ in every case. The chains ran for $4.7\times10^{4}$ to $1.9\times10^{5}$ steps with mean acceptance fractions of 0.18 to 0.27. All walkers are retained in the posteriors.

The comparison fits of Section~\ref{sec:comparison} were run on 17 cores of an Intel Core i9-10980XE (3.0~GHz). One step took $\approx0.06$~s for the SSA-superposition model and $\approx2.2$~s for the full model, and the fits converged after $1.89\times10^{5}$ and $1.22\times10^{5}$ steps, respectively. The total run times were thus $\approx3$ and $\approx74$~hours; the gain is smaller than the factor of $\sim10^3$ per evaluation because of parallelization overhead and the longer SSA chain.

\subsection{Posterior Distributions}\label{app:corner}
\begin{figure*}
  \centering
  \includegraphics[width=0.6\textwidth]{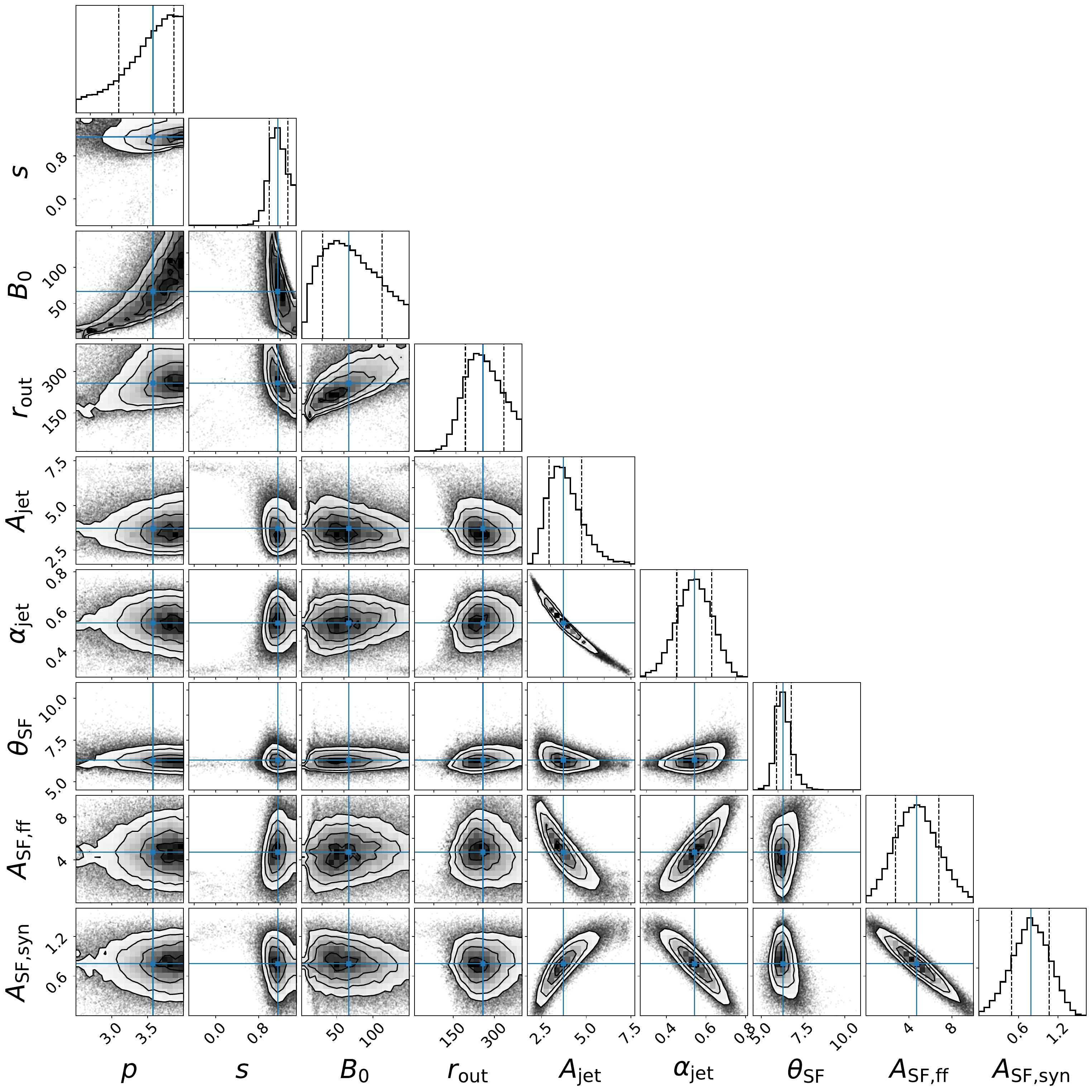}
  \caption{Posterior distributions for the cylindrical geometry. The blue lines and points mark the posterior medians, the dashed lines the 16th and 84th percentiles, and the contours the $1\sigma$, $2\sigma$, and $3\sigma$ credible regions. All nine parameters have unimodal posteriors; the corresponding values are listed in Table~\ref{tab:results}.}
  \label{fig:corner_slab}
\end{figure*}

\begin{figure*}
  \centering
  \includegraphics[width=0.5\textwidth]{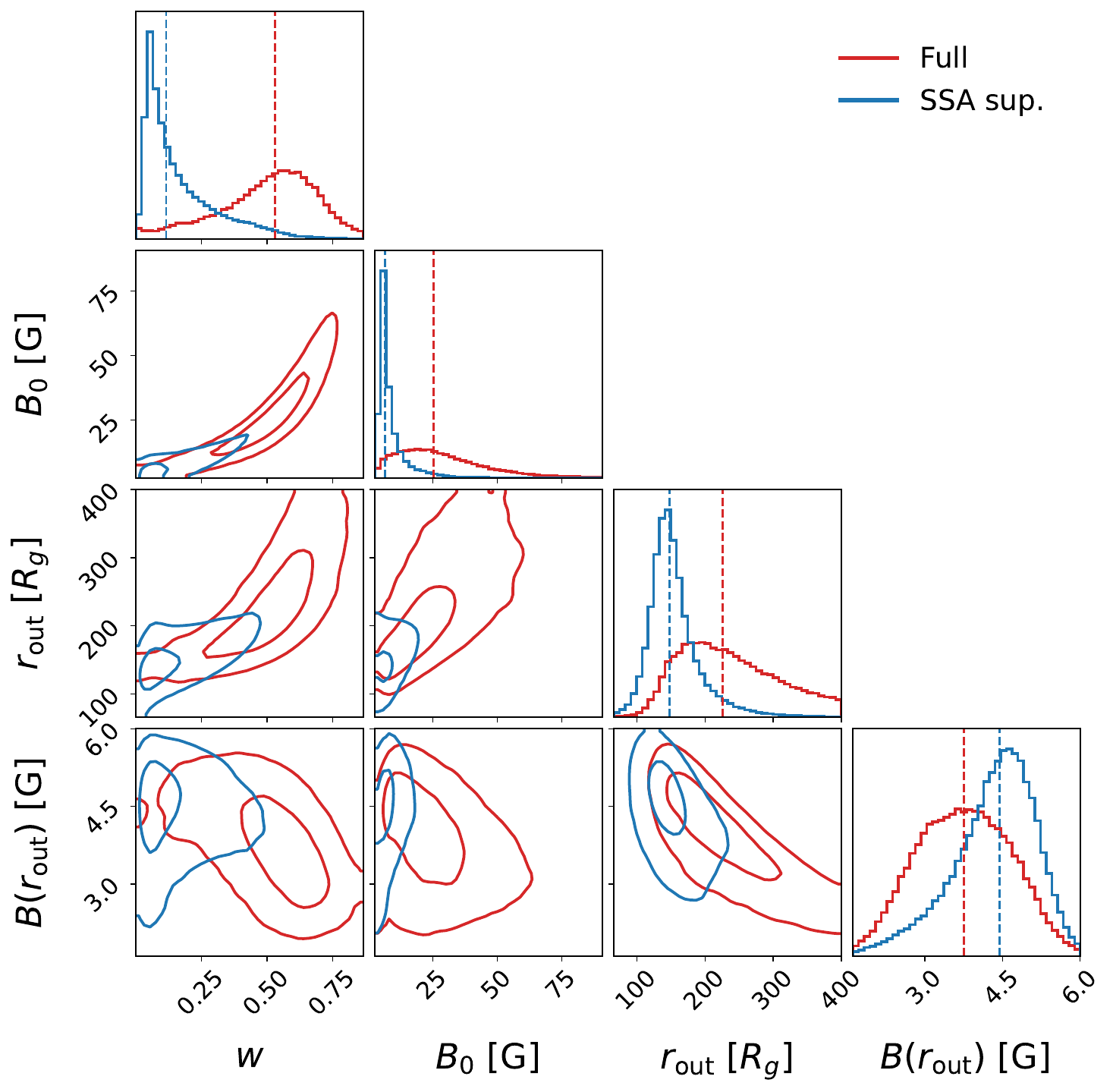}
  \caption{Posterior distributions of $w$, $B_0$, $r_{\rm out}$, and $B(r_{\rm out})$ for the full (red) and SSA-superposition (blue) fits with the common radial index and $p=3$ (Table~\ref{tab:analytic}). For the SSA-superposition fit, $B_0$ and $r_{\rm out}$ are derived from the posterior samples of $(w,\,f_{\rm out},\,\nu_{\rm out})$ through Equations~(\ref{eq:rout_analytic}) to (\ref{eq:B0_analytic}), so that their implied priors are not uniform; $B(r_{\rm out})$ is derived for both fits. The ranges of $w$ and $r_{\rm out}$ end at the prior bounds, $w\ge0$ and $r_{\rm out}\le400\,R_g$ (Table~\ref{tab:priors}). Dashed lines mark the posterior medians, and contours the $1\sigma$ and $2\sigma$ credible regions.}
  \label{fig:corner_comp}
\end{figure*}

Figure~\ref{fig:corner_slab} shows the posterior distribution for the cylindrical geometry, the reference model, and Figure~\ref{fig:corner_comp} compares the posteriors of $w$, $B_0$, and $r_{\rm out}$ from the full and SSA model fits with the common radial index.

\end{document}